\documentclass[sigconf]{acmart}

\copyrightyear{2026}
\acmYear{2026}
\setcopyright{cc}
\setcctype{by}
\acmConference[PACT '26]{International Conference on Parallel Architectures and Compilation Techniques}{October 19--22, 2026}{Chicago, IL, USA}
\acmBooktitle{International Conference on Parallel Architectures and Compilation Techniques (PACT '26), October 19--22, 2026, Chicago, IL, USA}
\acmDOI{10.1145/3838684.3846838}
\acmISBN{979-8-4007-2915-7/2026/10}

\usepackage{multirow}
\usepackage{enumitem}
\usepackage[ruled,vlined,linesnumbered]{algorithm2e}
\SetAlgoSkip{}
\SetAlgoInsideSkip{}
\SetAlgoNlRelativeSize{-1}
\setlist[itemize]{noitemsep,topsep=2pt,partopsep=0pt,parsep=0pt}
\setlist[enumerate]{noitemsep,topsep=2pt,partopsep=0pt,parsep=0pt}
\renewcommand{\arraystretch}{0.9}
\usepackage{tikz}
\usepackage{pgfplots}
\pgfplotsset{compat=1.16}
\usetikzlibrary{arrows.meta, positioning, calc, decorations.pathreplacing, decorations.pathmorphing}
\newcommand{\tikzfigfonts}{%
  \renewcommand{\rmdefault}{lmr}\renewcommand{\sfdefault}{lmss}%
  \renewcommand{\ttdefault}{lmtt}%
  \renewcommand{\normalsize}{\fontsize{10}{12}\selectfont}%
  \renewcommand{\small}{\fontsize{9}{11}\selectfont}%
  \renewcommand{\footnotesize}{\fontsize{8}{9.5}\selectfont}%
  \renewcommand{\scriptsize}{\fontsize{7}{8}\selectfont}%
  \renewcommand{\tiny}{\fontsize{5}{6}\selectfont}%
  \normalfont\normalsize}
\newsavebox{\tikzfigbox}
\newcommand{\tikzfig}[2][]{%
  \sbox{\tikzfigbox}{\tikzfigfonts\setlength{\fboxsep}{2pt}%
    \setlength{\fboxrule}{0pt}\fbox{#2}}%
  \if\relax\detokenize{#1}\relax\usebox{\tikzfigbox}%
  \else\resizebox{#1}{!}{\usebox{\tikzfigbox}}\fi}

\usepackage{listings}

\lstdefinestyle{halide}{
  basicstyle=\ttfamily\scriptsize,
  breaklines=true,
  breakatwhitespace=true,
  columns=fullflexible,
  keepspaces=true,
  frame=single,
  framerule=0.5pt,
  rulecolor=\color{blue!60},
  backgroundcolor=\color{blue!5},
  language=C++,
  keywordstyle=\color{blue!80!black}\bfseries,
  commentstyle=\color{green!60!black}\itshape,
  stringstyle=\color{red!70!black},
  emphstyle=\color{purple!70!black}\bfseries,
  emph={compute_root,aie_tile_size,aie_cores,aie_fuse_with,
        aie_matmul_tile,aie_reduction_tile,aie_kernel,aie_tap,
        aie_tile_assignment,aie_dataflow,buffer_depth,
        input_layout,l2_staging_factor,ColumnMajor},
  morekeywords={Func,Var,Buffer,Input,Output,Generator,GeneratorParam,
                cast,uint8_t,uint16_t,int16_t,int32_t,clamp,select,
                RDom,sum,tile,parallel,vectorize,unroll,reorder},
  numbers=none,
  xleftmargin=0.5em,
  xrightmargin=0.5em,
  aboveskip=2pt,
  belowskip=2pt,
  tabsize=2,
  showstringspaces=false,
}

\lstdefinestyle{mlir}{
  basicstyle=\ttfamily\scriptsize,
  breaklines=true,
  breakatwhitespace=true,
  columns=fullflexible,
  keepspaces=true,
  frame=single,
  framerule=0.5pt,
  rulecolor=\color{orange!60},
  backgroundcolor=\color{orange!5},
  language={},
  keywordstyle=\color{orange!80!black}\bfseries,
  commentstyle=\color{gray!70}\itshape,
  stringstyle=\color{teal!80!black},
  emphstyle=\color{violet!80!black}\bfseries,
  emph={aie.tile,aie.objectfifo,aie.objectfifo.subview.access,
        aie.core,aie.end,aie.buffer,aie.objectfifo.acquire,
        aie.objectfifo.release,aiex.npu.dma_memcpy_nd,
        aiex.npu.sync,memref.alloc,func.func,affine.for,
        arith.muli,arith.addi,memref.load,memref.store},
  morekeywords={module,func,return,memref,index,i16,i32,f32,
                Consume,Produce},
  numbers=none,
  xleftmargin=0.5em,
  xrightmargin=0.5em,
  aboveskip=2pt,
  belowskip=2pt,
  tabsize=2,
  showstringspaces=false,
}

\lstdefinestyle{python}{
  basicstyle=\ttfamily\scriptsize,
  breaklines=true,
  breakatwhitespace=true,
  columns=fullflexible,
  keepspaces=true,
  frame=single,
  framerule=0.5pt,
  rulecolor=\color{teal!60},
  backgroundcolor=\color{teal!5},
  language=Python,
  keywordstyle=\color{teal!80!black}\bfseries,
  commentstyle=\color{gray!70}\itshape,
  stringstyle=\color{orange!80!black},
  emphstyle=\color{violet!80!black}\bfseries,
  emph={ObjectFifo,Worker,Runtime,Program,Kernel,Buffer,
        acquire,release,fill,drain,cons,prod,sequence,
        start,forward},
  morekeywords={def,with,as,np,ndarray,dtype,range_,append,int32},
  numbers=none,
  xleftmargin=0.5em,
  xrightmargin=0.5em,
  aboveskip=2pt,
  belowskip=2pt,
  tabsize=2,
  showstringspaces=false,
}

\newcommand{\toolname}{AIEHalide}
\newcommand{\aiehalide}{\toolname{}}

\newcommand{\Tm}{T_m}     % L1 tile dimension along M
\newcommand{\Tk}{T_k}     % L1 tile dimension along K
\newcommand{\Tn}{T_n}     % L1 tile dimension along N
\newcommand{\Kmt}{K_{mt}} % L2 staging size = sigma * T_k
\newcommand{\sfac}{\sigma} % L2 staging factor
\newcommand{\dA}{\delta_A} % channel buffer depth for A
\newcommand{\dB}{\delta_B} % channel buffer depth for B
\newcommand{\dC}{\delta_C} % channel buffer depth for C
\newcommand{\Cmax}{C_{\max}} % max core count



\begin{document}

\title{AIEHalide: Compiling Halide to Spatial NPU
       Dataflow\texorpdfstring{\\}{ }with Constrained Autoscheduling}

\author{Abnikant Singh}
\affiliation{%
  \department{Computer Systems Group}
  \institution{International Institute of Information Technology Hyderabad}
  \city{Hyderabad}
  \country{India}}
\affiliation{%
  \institution{AMD Inc.}
  \city{BENGALURU}
  \country{India}}
\email{abnikant.singh@research.iiit.ac.in}

\author{Suresh Purini}
\affiliation{%
  \department{Computer Systems Group}
  \institution{International Institute of Information Technology Hyderabad}
  \city{Hyderabad}
  \country{India}}
\email{suresh.purini@iiit.ac.in}

\begin{abstract}
AMD XDNA\texttrademark{} neural processing units (NPUs) are integrated
into general-purpose processors such as Ryzen\texttrademark{}~AI,
delivering high performance-per-watt for machine-learning and
image-processing pipelines.
The architecture is a spatial array of tiles, each hosting a VLIW
processor with SIMD execution units and 64\,KB of scratchpad,
interconnected by a programmable network for explicit
dataflow.
This explicit dataflow can deliver high throughput, but achieving it
requires careful programming: computation distributed across tiles,
data movement staged through a three-level scratchpad hierarchy, and
intra-tile SIMD pipelines fully utilized---all under hard
scratchpad-capacity constraints.
IRON~\cite{iron} provides a close-to-metal Python programming
model with full control over dataflow topology, DMA descriptors,
and tile placement.  A complementary high-level path is missing: one that maps
programs to the spatial dataflow architecture, automates tile
placement and data plumbing, and ports cleanly across
hardware generations.

We present \aiehalide{}, to our knowledge the first compiler that
maps Halide programs onto spatial dataflow NPUs.
Halide programs map naturally onto NPU dataflow: pipeline stages
become compute tiles, and producer--consumer edges become streaming
channels.
Scheduling directives control tile sizes, core mappings, and data
layouts, and the algorithm--schedule separation provides
cross-generation portability.
The compiler derives DMA descriptors, buffer depths, and host
sequences automatically, emitting MLIR lowered through the
mlir-aie toolchain.
An autoscheduler formulates NPU scheduling as a feasibility-first
search over tile geometries, buffer depths, and data layouts under
hard, compile-or-fail scratchpad and channel
constraints, ranked by an analytical cost model.

On two NPU generations the same Halide source achieves int8 GEMM
throughput of 5.42\,TOPS on XDNA (53\% of peak) and 25.46\,TOPS on
XDNA\,2 (62\% of peak), reducing user code by $2.8\times$.
The autoscheduler discovers asymmetric tile shapes and
platform-specific layouts without manual tuning.
Beyond GEMM, 43~operators---including multi-stage stencil and
normalization pipelines---compile and pass verification on both
generations with no source changes; deeply fused ML pipelines
remain future work.
\end{abstract}

\maketitle

% Trademark notice is attached as a standard footnote on the first
% XDNA mention in introduction.tex, replacing the symbol-footnote form
% that the TAPS HTML/XML converter rejected.

\section{Introduction}
\label{sec:intro}

Spatial dataflow accelerators are reshaping on-device inference,
due to their performance-per-watt advantage over CPUs and GPUs.
AMD XDNA\texttrademark{}\footnote{AMD, the AMD Arrow logo, AMD Ryzen,
  AMD XDNA, Versal, Xilinx, and combinations thereof are trademarks of
  Advanced Micro Devices, Inc.} neural processing units (NPUs) pack a 2D
array of AI~Engine (AIE) tiles with Very Long Instruction Word
(VLIW) compute cores, connected via a network-on-chip (NoC) over
a three-level memory hierarchy.
The first generation, XDNA, has 20~tiles delivering
10\,TOPS; the second, XDNA\,2, has 32~tiles reaching
50\,TOPS~\cite{strikingbalance}.
They are integrated into SoCs such as Ryzen\texttrademark{}~AI,
targeting edge and consumer PCs.

Unlike CPUs and GPUs, where hardware caches absorb locality mistakes
at the cost of performance, AIE tiles impose \emph{hard} scratchpad
limits---exceeding L1 (per-tile private data memory, 64\,KB) or L2
(shared MemTile memory, 512\,KB per column) prevents compilation.
All data movement across the memory hierarchy is software-managed
through DMA descriptors and streaming
channels~\cite{iron,mlir-aie}.
Three challenges make productive NPU programming difficult today.

\paragraph{Explicit dataflow programming requires expert effort.}
Current NPU programming models interleave the algorithm with
detailed hardware decisions.  IRON~\cite{iron}, the primary
close-to-metal AIE framework, gives experts full control over
channel topology, buffer depths, DMA descriptors, and tile
placement---but a $4{\times}4$ GEMM takes
$\sim$250~lines of infrastructure alongside the compute, and a
two-stage blur pipeline $\sim$180.  Higher-level abstractions
such as ARIES~\cite{aries} reduce verbosity but still embed
tile sizes, layouts, and microkernel shapes in the algorithm
description.  Performance-critical decisions propagate
across the entire design, making iterative optimization costly
and error-prone.

\paragraph{Cross-generation portability remains a challenge.}
When hardware evolves---from XDNA to XDNA\,2---microkernel shapes
change (\texttt{mmul<4,8,4>} vs.\ \texttt{mmul<4,8,8>} for bf16),
register layouts differ, and accumulator widths grow
(512-bit on AIE2 vs.\ 2048-bit on AIE2P).
Because existing frameworks embed these parameters directly in
the program, every design is rewritten and re-tuned per
generation; the effort compounds across tens of operators.

\paragraph{Performance optimization spans a large parameter space.}
High utilization requires jointly selecting tile sizes, buffer
depths, layouts, L2 staging factors, and microkernel
shapes---a large parameter space whose axes interact in
non-obvious ways.
Recent work on AMD NPUs demonstrates that even single-axis tuning
matters substantially: reduction-dimension staging and input
layout alone yield large gains~\cite{strikingbalance};
asymmetric tile buffering independently improves arithmetic
intensity~\cite{asymmetricbuffering}.
Both rely on manual analysis and expert profiling.
No existing AMD NPU autoscheduler explores the joint space.

\vskip\medskipamount
We present \textbf{AIEHalide}, a compiler that maps
Halide~\cite{halide} programs onto AMD NPUs.
Halide's programming model maps directly onto a spatial dataflow
array: \texttt{Func}s linked by producer--consumer edges become
compute tiles joined by streaming channels, and fusion becomes
tile-local storage.  AIEHalide takes this \texttt{Func} graph as the
array's programming model, lowering it through mlir-aie~\cite{mlir-aie}
to hardware dataflow.
The core technical challenge is twofold: \emph{reconstructing}
pipeline structure from Halide's lowered IR---where stage
boundaries and dependence edges have been flattened---and mapping it
onto the NPU's \emph{physical, non-virtualized} L1/L2 scratchpads
under hard, compile-or-fail capacity and channel limits.

\vskip\medskipamount\noindent\textbf{Contributions.}

\begin{enumerate}[leftmargin=1.4em,itemsep=2pt]
\item \textbf{Halide-to-dataflow compilation with a schedule-driven
  control surface.}
  We compile Halide's functional IR to spatial NPU dataflow:
  standard Halide primitives drive NPU parameters
  (tile sizes, reduction blocking, core distribution,
  DMA sequences) without altering the algorithm language.  A small
  set of three optional NPU-specific directives
  (\texttt{aie\_dataflow}, \texttt{aie\_fuse\_with},
  \texttt{aie\_kernel})---none required for correctness---exposes
  buffer depths, L2 staging, layouts, stage fusion, and external
  kernel attachment.
  A centralized device model encodes tile grid, memory hierarchy,
  microkernel shapes, and DMA capabilities; updating it suffices
  to port programs across generations.
  Unlike hand-written mlir-aie, one Halide source yields both
  generations' dataflow, host application, and DMA sequences with a
  \emph{ranked} set of buildable schedules, and reuses an existing
  peak microkernel unchanged via \texttt{aie\_kernel}
  (\S\ref{sec:compiler},~\S\ref{sec:scheduling-api},~\S\ref{sec:hw-portability}).

\item \textbf{Constrained NPU autoscheduler.}
  We formulate NPU scheduling as constrained optimization,
  jointly searching tile sizes, core count, microkernel shape,
  buffer depths, L2 staging factor, and data layout.
  An analytical roofline cost model ranks candidates accurately.
  To our knowledge, this is the first autoscheduler for AMD NPUs
  that searches this joint parameter space
  (\S\ref{sec:autoscheduler}).

\item \textbf{Performance evaluation across two NPU generations
  from a single source.}
  On XDNA, int8 GEMM achieves 5.42\,TOPS (53\% of peak); on
  XDNA\,2, the same source reaches 25.46\,TOPS int8 (62\%) and
  6.18\,TOPS int16 (60\%)---zero source changes across
  generations.
  These numbers come from the best execution configurations the
  autoscheduler found per platform: asymmetric tiles and
  platform-specific layouts.
  The GEMM kernels are hand-optimized C++ attached via the
  \texttt{aie\_kernel} directive---this work targets dataflow
  optimization, not kernel optimization.
  The compiler does support auto-generated kernels for all
  operator classes, though auto-generated GEMM currently trails
  hand-optimized by ${\sim}$15--30\%.
  We evaluate seven GEMM dtypes, sizes $512$--$8192$,
  19~vision pipelines, and 24~ML operators on both platforms
  (\S\ref{sec:eval}).
\end{enumerate}

\section{Background and Motivation}
\label{sec:gap}

We introduce the AI~Engine tile array and its software-managed
memory hierarchy (\S\ref{sec:gap-arch}), illustrate the explicit
dataflow style used by IRON~\cite{iron}---the current close-to-metal
programming model (\S\ref{sec:gap-iron})---and show how the
\aiehalide{} compiler automates the same dataflow via Halide's
algorithm--schedule separation, while preserving expert control
(\S\ref{sec:gap-halide}).

\subsection{AI Engine Tile Array}
\label{sec:gap-arch}
\label{sec:gap-arch-tiling}

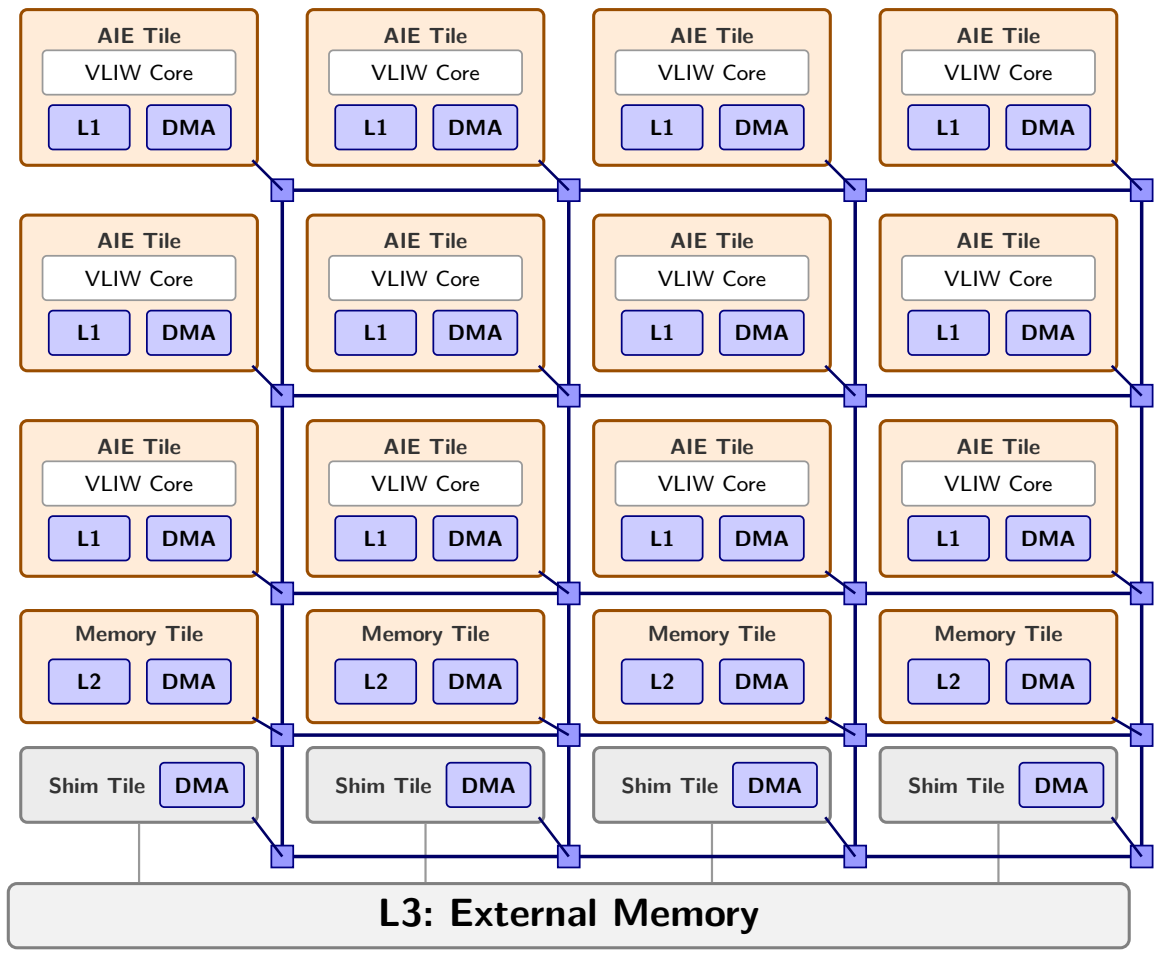
\begin{figure}[t]
\centering
\tikzfig[0.92\columnwidth]{\begin{tikzpicture}[
    font=\sffamily\scriptsize,
    >=Stealth,
    % Outer tile container
    aietile/.style={
      draw=orange!60!black, fill=orange!15, line width=0.7pt,
      minimum width=1.9cm, minimum height=1.25cm,
      rounded corners=1.5pt},
    memtilebox/.style={
      draw=orange!60!black, fill=orange!15, line width=0.7pt,
      minimum width=1.9cm, minimum height=0.9cm,
      rounded corners=1.5pt},
    shimtilebox/.style={
      draw=black!50, fill=gray!15, line width=0.7pt,
      minimum width=1.9cm, minimum height=0.6cm,
      rounded corners=1.5pt},
    % Inner component boxes
    proccore/.style={
      draw=black!40, fill=white, line width=0.4pt,
      minimum width=1.55cm, minimum height=0.35cm,
      rounded corners=1pt, font=\sffamily\tiny},
    l1box/.style={
      draw=blue!50!black, fill=blue!20, line width=0.4pt,
      minimum width=0.65cm, minimum height=0.28cm,
      rounded corners=1pt, font=\sffamily\tiny\bfseries},
    dmabox/.style={
      draw=blue!50!black, fill=blue!20, line width=0.4pt,
      minimum width=0.65cm, minimum height=0.28cm,
      rounded corners=1pt, font=\sffamily\tiny\bfseries},
    l2box/.style={
      draw=blue!50!black, fill=blue!20, line width=0.4pt,
      minimum width=1.1cm, minimum height=0.35cm,
      rounded corners=1pt, font=\sffamily\tiny\bfseries},
    % Title label inside tile
    tilelbl/.style={font=\sffamily\tiny\bfseries, text=black!80},
    % Interconnect
    conn/.style={draw=black!40, line width=0.5pt},
]

\def\colsep{2.3}
\def\rowsep{1.65}

% Column x-positions: 4 contiguous columns
\pgfmathsetmacro{\xA}{0}
\pgfmathsetmacro{\xB}{\colsep}
\pgfmathsetmacro{\xC}{\colsep*2}
\pgfmathsetmacro{\xD}{\colsep*3}

% =========================================================
% Macro to draw one AIE tile at (x,y)
% =========================================================
\newcommand{\drawaietile}[3]{% #1=name prefix, #2=x, #3=y
  \node[aietile] (#1) at (#2, #3) {};
  \node[tilelbl] at (#2, #3+0.42) {\textsf{AIE Tile}};
  \node[proccore] at (#2, #3+0.12) {VLIW Core};
  \node[l1box] at (#2-0.4, #3-0.32) {L1};
  \node[dmabox] at (#2+0.4, #3-0.32) {DMA};
}

% =========================================================
% Macro to draw one Memory tile at (x,y)
% =========================================================
\newcommand{\drawmemtile}[3]{% #1=name prefix, #2=x, #3=y
  \node[memtilebox] (#1) at (#2, #3) {};
  \node[tilelbl] at (#2, #3+0.25) {\textsf{Memory Tile}};
  \node[l1box] at (#2-0.4, #3-0.12) {L2};
  \node[dmabox] at (#2+0.4, #3-0.12) {DMA};
}

% =========================================================
% Macro to draw one Shim tile at (x,y)
% =========================================================
\newcommand{\drawshimtile}[3]{% #1=name prefix, #2=x, #3=y
  \node[shimtilebox] (#1) at (#2, #3) {};
  \node[tilelbl, anchor=west] at (#2-0.85, #3) {\textsf{Shim Tile}};
  \node[dmabox, minimum width=0.45cm, anchor=east] at (#2+0.85, #3) {DMA};
}

% =========================================================
% Draw 4 columns: 0,1 on left; 2,3 on right; dots in between
% =========================================================
\foreach \ci/\xpos in {0/\xA, 1/\xB, 2/\xC, 3/\xD} {
  % 3 rows of AIE tiles
  \foreach \ri in {0,1,2} {
    \pgfmathsetmacro{\yr}{4.5 - \ri*\rowsep}
    \drawaietile{at\ci\ri}{\xpos}{\yr}
  }
  % Memory tile
  \drawmemtile{mt\ci}{\xpos}{-0.15}
  % Shim tile
  \drawshimtile{sh\ci}{\xpos}{-1.1}
}

% =========================================================
% L3 External Memory bar
% =========================================================
\node[draw=black!50, fill=gray!10, line width=0.7pt,
      minimum width=9.0cm, minimum height=0.4cm,
      rounded corners=2pt, font=\sffamily\small\bfseries]
  (ddr) at ({(\xA+\xD)/2}, -2.15) {L3: External Memory};

% =========================================================
% Shim to DDR connections (outside NoC)
% =========================================================
\foreach \ci in {0,1,2,3} {
  \draw[conn] (sh\ci.south) -- (sh\ci |- ddr.north);
}

% =========================================================
% NoC streaming interconnect (routers at each tile, grid connects them)
% =========================================================
% Y-positions of horizontal bus lines (centered in gaps between tile edges)
% AIE tile half-height = 0.625, MemTile half-height = 0.45, Shim half-height = 0.3
\pgfmathsetmacro{\nocYa}{(4.5 - 0.625 + 4.5 - \rowsep + 0.625) / 2}    % gap between AIE row 0 bottom and row 1 top
\pgfmathsetmacro{\nocYb}{(4.5 - \rowsep - 0.625 + 4.5 - 2*\rowsep + 0.625) / 2} % gap between AIE row 1 bottom and row 2 top
\pgfmathsetmacro{\nocYc}{(4.5 - 2*\rowsep - 0.625 + -0.15 + 0.45) / 2} % gap between AIE row 2 bottom and MemTile top
\pgfmathsetmacro{\nocYd}{(-0.15 - 0.45 + -1.1 + 0.3) / 2}              % gap between MemTile bottom and Shim top
\pgfmathsetmacro{\nocYe}{(-1.1 - 0.3 + -2.15 + 0.2) / 2}               % gap between Shim bottom and DDR top

% Router style
\tikzset{router/.style={draw=blue!50!black, fill=blue!40,
  line width=0.4pt, rectangle, inner sep=0pt, minimum size=5pt}}

% X-positions of vertical bus lines: between columns + right boundary
\pgfmathsetmacro{\nocXa}{(\xA + \xB) / 2}    % between col 0-1
\pgfmathsetmacro{\nocXb}{(\xB + \xC) / 2}    % between col 1-2
\pgfmathsetmacro{\nocXc}{(\xC + \xD) / 2}    % between col 2-3
\pgfmathsetmacro{\nocXd}{\xD + 1.15}          % right of col 3 (clear of tile edge)

% Draw horizontal bus lines
\foreach \ny in {\nocYa, \nocYb, \nocYc, \nocYd, \nocYe} {
  \draw[blue!40!black, line width=0.8pt]
    (\nocXa, \ny) -- (\nocXd, \ny);
}

% Draw vertical bus lines (extend down to Shim router row)
\foreach \nx in {\nocXa, \nocXb, \nocXc, \nocXd} {
  \draw[blue!40!black, line width=0.8pt]
    (\nx, \nocYa) -- (\nx, \nocYe);
}

% Router symbols at all intersections (4 vlines x 5 hlines)
\foreach \nx in {\nocXa, \nocXb, \nocXc, \nocXd} {
  \foreach \ny in {\nocYa, \nocYb, \nocYc, \nocYd, \nocYe} {
    \node[router] at (\nx, \ny) {};
  }
}

% Stubs from bottom-right corner of each tile to nearest router
% Col 0 -> nocXa, Col 1 -> nocXb, Col 2 -> nocXc, Col 3 -> nocXd
% Shift start slightly inside the rounded corner to avoid visual gap.
% AIE tiles
\foreach \ci/\nx in {0/\nocXa, 1/\nocXb, 2/\nocXc, 3/\nocXd} {
  \foreach \ri/\ny in {0/\nocYa, 1/\nocYb, 2/\nocYc} {
    \draw[blue!40!black, line width=0.6pt]
      ([xshift=-1.5pt,yshift=1.5pt]at\ci\ri.south east) -- (\nx, \ny);
  }
}
% Memory tiles
\foreach \ci/\nx in {0/\nocXa, 1/\nocXb, 2/\nocXc, 3/\nocXd} {
  \draw[blue!40!black, line width=0.6pt]
    ([xshift=-1.5pt,yshift=1.5pt]mt\ci.south east) -- (\nx, \nocYd);
}
% Shim tiles
\foreach \ci/\nx in {0/\nocXa, 1/\nocXb, 2/\nocXc, 3/\nocXd} {
  \draw[blue!40!black, line width=0.6pt]
    ([xshift=-1.5pt,yshift=1.5pt]sh\ci.south east) -- (\nx, \nocYe);
}

\end{tikzpicture}}
\caption{Simplified AMD AIE tile-array architecture.
  Each AIE~tile contains a VLIW processor core, 64\,KB L1
  scratchpad, and a DMA engine.
  Memory tiles provide shared 512\,KB L2 storage per column;
  shim tiles bridge the array to external DDR (L3).
  The figure is schematic: actual XDNA has $4{\times}5 = 20$
  compute tiles; XDNA\,2 has $4{\times}8 = 32$ compute tiles.}
\label{fig:aie-arch}
\Description{AMD AIE tile array in simplified block style:
  4 columns of 3 rows of AIE tiles each showing VLIW Core, L1, and DMA,
  with horizontal ellipses between columns 1 and 2 indicating extensibility.
  One row of Memory Tiles with L2 and DMA; one row of Shim Tiles with DMA;
  L3 external memory bar at bottom.}
\end{figure}

AMD Ryzen\texttrademark{}~AI processors integrate an AI~Engine (AIE)
tile array as an on-chip NPU~\cite{versal}.
Figure~\ref{fig:aie-arch} shows the XDNA (AIE2) layout: 5 columns
of 4 compute tiles (20~cores at 1.25\,GHz, 512-bit VLIW vector
units), one memory tile per column (\emph{MemTile}),
and a row of \emph{shim} DMA tiles---interface tiles that
bridge the array to external DDR memory---at the boundary.
Each compute tile delivers 256~int8 MACs per cycle
(64~int16, 16~int32, or 8~FP32), for an aggregate peak of
${\sim}$10\,TOPS (int8).
The second-generation XDNA\,2 (AIE2P) array doubles the array to
8 columns (32~cores) and widens each tile's datapath to
512~int8 MACs/cycle, reaching
${\sim}$50\,TOPS~\cite{strikingbalance}.

\paragraph{Software-managed three-level hierarchy.}
AIE tiles have \emph{no} hardware caches.
All data movement is explicit and staged through three levels:
\textbf{L1} (64\,KB private scratchpad per compute tile),
\textbf{L2} (512\,KB per MemTile, shared across the column's
compute tiles), and \textbf{L3} (external double data rate (DDR)
memory, via shim DMAs).
L1 is a \emph{hard} capacity constraint: exceeding 64\,KB
prevents compilation.
Every inter-level transfer is programmed as a DMA buffer
descriptor (BD) with multi-dimensional sizes and strides
(3D on compute/shim tiles, 4D on memory tiles), and every
inter-tile exchange travels over a configurable streaming
channel synchronized by hardware locks.
Because each BD dimension has its own size and stride, a DMA can
reorder the data it streams, so an operand can arrive in a different
layout than the one it had in memory.  \S\ref{sec:dma-layout} builds
on this to perform layout reformats during the transfer itself, at no
compute-side cost.

\paragraph{ObjectFIFOs.}
The \texttt{mlir-aie}~\cite{mlir-aie} toolchain exposes streaming
channels via \texttt{aie.objectfifo}: a typed, configurable-depth
queue in which producers acquire/write/release slots and consumers
acquire/read/release them.  A single
ObjectFIFO may broadcast to several consumers.  ObjectFIFOs are
the lowest-level data-movement primitive an IRON programmer
works with: every pipeline edge, every
L3$\rightarrow$L2$\rightarrow$L1 staging step, and every
inter-tile broadcast is expressed by hand as one or more of them.
Listing~\ref{lst:iron-blur-sharpen} in the next subsection shows
ObjectFIFOs in a concrete IRON design.

\subsection{Explicit Dataflow with IRON}
\label{sec:gap-iron}

To illustrate the explicit dataflow style, consider a
two-stage pipeline:
\textbf{stage~1} computes a three-point horizontal blur
$b(x,y) = (\mathrm{in}(x{-}1,y) + \mathrm{in}(x,y) +
\mathrm{in}(x{+}1,y))/3$, and
\textbf{stage~2} computes an unsharp sharpen
$s(x,y) = \mathrm{clamp}(2\cdot\mathrm{in}(x,y) - b(x,y), 0, 255)$.
The sharpen stage reads \emph{both} the blurred output and the
original input---a canonical producer--consumer dataflow with
a broadcast.

Listing~\ref{lst:iron-blur-sharpen} shows the design in IRON's
Python API~\cite{iron} (Worker/Runtime/Program style).  IRON
gives the programmer full control over the dataflow, essential
for tuning expert kernels.  The design makes several hardware
decisions explicit:

\begin{lstlisting}[style=python,
  caption={Two-stage blur~$\rightarrow$~sharpen pipeline in IRON.
           Algorithm occupies only the inner loop bodies (tagged
           \textsc{alg}); everything else is data-movement plumbing.},
  label=lst:iron-blur-sharpen,float=t,
  abovecaptionskip=6pt,belowcaptionskip=4pt]
from aie.iron import ObjectFifo, Worker, Runtime, Program
from aie.iron.placers import SequentialPlacer
from aie.iron.device import NPU1Col1
import numpy as np
H, W = 4, 64
tty = np.ndarray[(H, W),    np.dtype[np.int16]]
mty = np.ndarray[(H, 16*W), np.dtype[np.int16]]
# Data channels
f_in  = ObjectFifo(tty, depth=2)
f_mid = ObjectFifo(tty, depth=2)
f_out = ObjectFifo(tty, depth=2)
# 1->many broadcast for sharpen
in_for_blur    = f_in.cons()
in_for_sharpen = f_in.cons()
# Stage 1: horizontal blur
def blur_fn(of_in, of_out):
    a = of_in.acquire(1)
    b = of_out.acquire(1)
    for i in range_(H):              # ALG
        for j in range_(1, W-1):     # ALG
            b[i,j] = (a[i,j-1]+a[i,j]+a[i,j+1])//3
    of_in.release(1); of_out.release(1)
blur_w = Worker(blur_fn,
    fn_args=[in_for_blur, f_mid.prod()])
# Stage 2: unsharp
def sharp_fn(of_orig, of_blur, of_out):
    o = of_orig.acquire(1)
    b = of_blur.acquire(1)
    c = of_out.acquire(1)
    for i in range_(H):              # ALG
        for j in range_(W):          # ALG
            v = 2*o[i,j] - b[i,j]
            c[i,j] = max(0, min(255, v))
    of_orig.release(1); of_blur.release(1)
    of_out.release(1)
sharp_w = Worker(sharp_fn,
    fn_args=[in_for_sharpen, f_mid.cons(), f_out.prod()])
# Runtime: host DMA + worker orchestration
rt = Runtime()
with rt.sequence(mty, mty) as (in_buf, out_buf):
    rt.start(blur_w, sharp_w)
    rt.fill (f_in.prod(),  in_buf,
             sizes=[1,1,H,16*W], strides=[0,0,16*W,1])
    rt.drain(f_out.cons(), out_buf,
             sizes=[1,1,H,16*W], strides=[0,0,16*W,1],
             wait=True)
print(Program(NPU1Col1(), rt).resolve_program(
    SequentialPlacer()))
\end{lstlisting}

\begin{enumerate}
\item \textbf{Data channels.}
  Three ObjectFIFOs carry data between stages, each with
  an explicit element type, tile shape, and buffer depth.

\item \textbf{Broadcast topology.}
  The input is consumed by both blur and sharpen; two
  consumer handles (\texttt{f\_in.cons()}) express this
  broadcast to the DMA engine.

\item \textbf{Acquire/release protocol.}
  Each core function acquires input and output slots,
  computes, and releases them in matching order---the
  protocol that drives the streaming pipeline.

\item \textbf{DMA descriptors.}
  The runtime sequence programs shim DMA
  \texttt{sizes}/\texttt{strides} that must agree with the
  ObjectFIFO element shapes and the L3 image layout.

\item \textbf{Worker--handle wiring.}
  Each worker is constructed from a core function and an
  explicit list of ObjectFIFO endpoints; a placer automatically
  maps workers to physical tiles.
\end{enumerate}

\noindent This explicit style delivers fine-grained control
valuable for peak-performance tuning.  The trade-off is that
the algorithm---the two inner-loop bodies tagged \texttt{ALG}
in Listing~\ref{lst:iron-blur-sharpen}---is interleaved with
data-movement logic, and performance-critical decisions
(tile sizes, layout, channel topology) propagate across the
entire listing; in larger pipelines, additional decisions
(L2 staging, microkernel selection) compound the problem.
\aiehalide{} automates these infrastructure decisions from a
higher-level description while preserving expert override
where needed.

\subsection{The Same Pipeline in Halide}
\label{sec:gap-halide}

Halide~\cite{halide} separates the \emph{algorithm}---what to
compute---from the \emph{schedule}---how and where to compute it.
Listing~\ref{lst:halide-blur-sharpen} expresses the same
blur$\rightarrow$sharpen pipeline.

\begin{lstlisting}[style=halide,
  caption={Blur~$\rightarrow$~sharpen pipeline in Halide:
           4 algorithm lines + 2 schedule lines.},
  label=lst:halide-blur-sharpen,float=t,
  abovecaptionskip=6pt,belowcaptionskip=4pt]
Func input, blur, sharpen;
input(x, y)   = in_buf(x, y);
blur(x, y)    = (input(x-1,y)+input(x,y)+input(x+1,y))/3;
sharpen(x, y) = clamp(2*input(x,y)-blur(x,y), 0, 255);

blur.compute_root();    // stage 1 AIE core
sharpen.compute_root(); // stage 2 AIE core
\end{lstlisting}

The algorithm is 4 lines: three \texttt{Func}s with
producer--consumer edges expressed by name references
(\texttt{sharpen} reads \texttt{blur} and \texttt{input}).
The schedule is 2 lines: \texttt{compute\_root()} marks each
stage as a distinct pipeline node.  The compiler derives
ObjectFIFOs, acquire/release sequences, DMA descriptors, and
the runtime sequence automatically; the broadcast of \texttt{input}
is implicit in the \texttt{Func} reference graph and reconstructed
from the IR (\S\ref{sec:dag}).

\paragraph{Scheduling is the control surface, not the algorithm.}
The algorithm is identical to a CPU- or GPU-targeted Halide
program; only the schedule changes, mapping standard Halide
primitives onto NPU parameters.
Listing~\ref{lst:halide-gemm} shows this on GEMM: from 3
algorithm lines and 4 schedule lines the compiler
(\S\ref{sec:compiler}) derives the L1 tile
$(T_m{=}64, T_k{=}64, T_n{=}32)$, the core distribution over
the $4{\times}4$ grid, the ObjectFIFO topology, and every DMA
descriptor.
An IRON implementation of this kernel is $\sim$250~lines of
Python; the Halide source is 7~lines that compile to the same
dataflow.
The remainder of the paper explains how the compiler bridges
the two representations and how the constrained autoscheduler
(\S\ref{sec:autoscheduler}) searches the schedule space.
\begin{lstlisting}[style=halide,
  caption={Halide GEMM: 3 algorithm lines + 4 schedule lines.},
  label=lst:halide-gemm,float=t,
  abovecaptionskip=6pt,belowcaptionskip=4pt]
// Algorithm: C = A * B  (bf16 -> f32)
RDom r(0, K);
C(i, j) = 0.0f;
C(i, j) += cast<float>(A(i,r))*cast<float>(B(r,j));

// Schedule: standard Halide
C.tile(i, j, io, jo, ii, ji, 64, 32);  // spatial
C.split(r.x, ro, ri, 64);              // reduction
C.reorder(ri, ii, ji, ro, io, jo);     // loop order
C.vectorize(ji).vectorize(ii);         // vectorize
\end{lstlisting}

\section{Compiler Architecture}
\label{sec:compiler}

\begin{figure}[t]
\centering
\tikzfig[0.98\columnwidth]{\begin{tikzpicture}[
    font=\scriptsize\sffamily,
    >=Stealth,
    main/.style={rounded corners=3pt, draw=black!50, line width=0.6pt,
                 fill=green!15, inner xsep=5pt, inner ysep=2.5pt},
    file/.style={rounded corners=2pt, draw=black!40, line width=0.5pt,
                 fill=yellow!12, inner xsep=4pt, inner ysep=2pt,
                 font=\scriptsize\ttfamily},
    tool/.style={rounded corners=3pt, draw=black!40, line width=0.5pt,
                 fill=gray!12, inner xsep=5pt, inner ysep=2.5pt},
    ext/.style={rounded corners=3pt, draw=black!40, line width=0.5pt,
                fill=red!8, inner xsep=4pt, inner ysep=2pt},
    emph/.style={rounded corners=4pt, draw=black!50, line width=0.7pt,
                 fill=#1, inner xsep=6pt, inner ysep=3pt, align=center},
    arr/.style={->, line width=0.55pt, draw=black!55},
    darr/.style={->, densely dashed, line width=0.55pt, draw=black!50},
    or/.style={font=\scriptsize\itshape, text=black!50},
]

% Swimlane backgrounds
\fill[blue!6, rounded corners=5pt]   (-3.8,-0.9) rectangle (-1.5,-5.0);
\fill[green!6, rounded corners=5pt]  (-0.5,-0.9) rectangle (3.3,-5.0);
\fill[orange!6, rounded corners=5pt] (4.5,-0.9)  rectangle (6.3,-5.0);

% Lane headers
\node[font=\scriptsize\sffamily\bfseries, text=blue!60]
  at (-2.65,-1.1) {(a) DATAFLOW};
\node[font=\scriptsize\sffamily\bfseries, text=green!50!black]
  at (1.4,-1.1) {(b) COMPUTE};
\node[font=\scriptsize\sffamily\bfseries, text=orange!60!black]
  at (5.4,-1.1) {(c) HOST};

% TOP: Halide Generator
\node[emph=blue!20] (halide) at (1.4,0)
  {\textbf{Halide Generator}};

% Lane 1: Dataflow (direct MLIR)
\node[main] (cgaie)   at (-2.65,-1.7) {CodeGen\_AIE\_MLIR};
\node[file] (aiemlir) at (-2.65,-2.8) {dataflow.mlir};

% Lane 2: Compute — TWO paths
% Path A: Auto kernel (left sub-lane)
\node[main, align=center] (autok)
  at (0.3,-1.75) {Auto Kernel\\[-1pt]{\tiny(AIEAutoTransform)}};
\node[file] (akmlir) at (0.3,-2.7) {auto\_kernel.mlir};
\node[tool] (aieopt) at (0.3,-3.5) {aie-opt + Peano};
\node[file] (ako)    at (0.3,-4.3) {kernel.o};

% Path B: External kernel (right sub-lane)
\node[ext, align=center] (extk)
  at (2.5,-1.75) {\texttt{aie\_kernel}\\[-1pt]{\tiny(external C++)}};
\node[file] (mmcc) at (2.5,-2.7) {kernel.cc};
\node[tool] (peano2) at (2.5,-3.5) {Peano (on HW)};
\node[file] (eko)    at (2.5,-4.3) {kernel.o};

% "or" between paths — vertically centered between path top (autok at -1.75)
% and path bottom (ako at -4.3); midpoint ~ -3.0
\node[or] at (1.4,-3.0) {\textbf{or}};

% Lane 3: Host
\node[main] (host)  at (5.4,-1.7) {MainFuncGenerator};
\node[file] (tcpp)  at (5.4,-2.5) {test.cpp};

% Bottom: merge & output (centered horizontally)
\node[emph=orange!20]     (aiecc)  at (1.4,-5.5) {\textbf{aiecc.py}};
\node[emph=blue!50, text=white] (xclbin) at (1.4,-6.4) {\textbf{final.xclbin}};
\node[emph=red!22]        (npu)    at (5.4,-6.4) {\textbf{Run on AMD NPU}};

% Arrows from Halide
\draw[arr] (halide.south) -- ++(0,-0.35) -| (cgaie.north);
% Compute: arrow from halide going down through a fork point above the
% lane headers, then horizontal+vertical into each compute path. Match
% the same vertical headroom as DATAFLOW and HOST routes (~0.8 cm drop).
\coordinate (cfork) at (1.4,-0.75);
\draw[arr] (halide.south) -- (cfork) -| (autok.north);
\draw[arr] (cfork) -| (extk.north);
\draw[arr] (halide.south) -- ++(0,-0.35) -| (host.north);

% Vertical flows — dataflow
\draw[arr] (cgaie) -- (aiemlir);

% Vertical flows — auto kernel
\foreach \a/\b in {autok/akmlir, akmlir/aieopt, aieopt/ako}
    \draw[arr] (\a) -- (\b);

% Vertical flows — external kernel
\foreach \a/\b in {extk/mmcc, mmcc/peano2, peano2/eko}
    \draw[arr] (\a) -- (\b);

% Host
\draw[arr] (host) -- (tcpp);

% Merge to aiecc — through a junction above so all three approach from above
\coordinate (afork) at (1.4,-5.0);
\draw[arr] (aiemlir) |- (afork);
\draw[arr] (ako)     |- (afork);
\draw[arr] (eko)     |- (afork);
\draw[arr] (afork) -- (aiecc);

% Final outputs
\draw[arr]  (aiecc)  -- (xclbin);
\draw[arr]  (xclbin) -- (npu);
\draw[arr]  (tcpp.south) -| (npu.north);

\end{tikzpicture}}
\caption{\aiehalide{} compilation flow.
  Three concurrent paths converge at \texttt{aiecc.py}:
  (a) a \textbf{dataflow path} emitting AIE/AIEX MLIR with
  \texttt{link\_with} references to kernel objects;
  (b) a \textbf{kernel path} that supplies kernels either
  auto-generated (via \texttt{aie-opt} + Peano~\cite{llvm-aie}) or
  as external hand-optimized C++ via \texttt{aie\_kernel};
  and (c) a \textbf{host path} emitting an XRT application.
  Together they produce an \texttt{xclbin} binary.}
\label{fig:flow}
\Description{Block diagram showing three parallel code generation paths
  (dataflow, auto/external compute, host) from a Halide generator,
  converging at aiecc.py to produce an xclbin binary deployed on
  an AMD NPU.}
\end{figure}
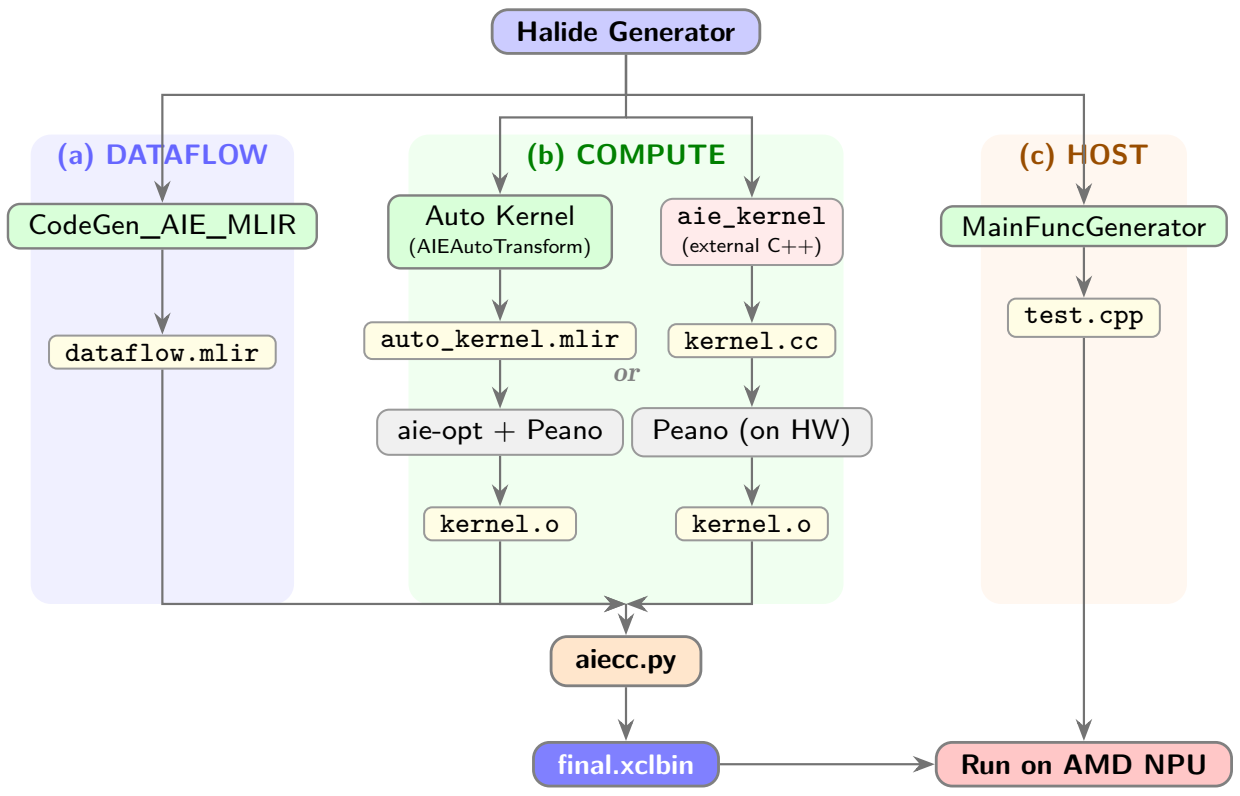

A Halide pipeline implicitly describes a dataflow graph: each
\texttt{Func} is a compute node, inter-\texttt{Func} references are
producer--consumer edges, and scheduling directives determine tile
sizes and loop ordering.
Mapping this onto a spatial NPU is conceptually
direct---\texttt{Func}s become AIE compute tiles, dataflow edges
become streaming channels---but Halide's lowering flattens the
structure into nested loops, dissolving stage boundaries and
removing explicit dependence edges.
AIEHalide's core task is to recover this structure from the lowered
intermediate representation (IR) and emit a complete NPU
application---dataflow, kernels, and host code---from a single Halide
generator.
The algorithm language is unchanged from Halide; standard scheduling
primitives drive the default flow, with a small set of optional
NPU-specific directives available for performance tuning
(Table~\ref{tab:directives}).

Three concurrent compilation paths produce the artifacts
(Figure~\ref{fig:flow}):
(a)~a \emph{dataflow path} that recovers schedule and DAG from lowered IR and emits
the AIE/AIEX dialect~\cite{mlir-aie} of MLIR~\cite{mlir}---tile
placement, streaming channels, DMA descriptors, and runtime
sequences;
(b)~a \emph{kernel path} that produces each core's compute
kernel---by default lowering the Halide compute expressions through
the linalg, transform, and AIEVec dialects~\cite{mlir-aie}, or
attaching a hand-tuned external microkernel when a \texttt{Func}
declares \texttt{aie\_kernel()} (\S\ref{sec:kernels}); and
(c)~a \emph{host path} that emits a Xilinx\texttrademark{} Runtime
(XRT) application for buffer management and NPU invocation.
The dataflow MLIR, the per-core ELF that Peano~\cite{llvm-aie}
produces (either from the AIEVec lowering or from compiling an
external C++ kernel), and the host application all flow into
\texttt{aiecc.py}, which assembles the result into an
\texttt{xclbin} binary.

\subsection{Scheduling API and Dataflow Control}
\label{sec:scheduling-api}

The compiler's interface to the user is the standard Halide scheduling
language.
The algorithm is written as Halide \texttt{Func}s; the schedule is
expressed with Halide's existing primitives
(Table~\ref{tab:directives}).
The compiler interprets these against the lowered IR
(via the \texttt{analyze\_schedule\_from\_ir} pass; \S\ref{sec:dag})
and derives all NPU-specific parameters automatically.
The same schedule that produces a correct CPU binary also produces a
correct NPU binary; no AIE-specific syntax is required for default
behavior.

Table~\ref{tab:directives} lists each primitive and the NPU parameter
it drives.
GEMM serves as the running example here; the same primitives drive
elementwise, reduction, stencil, and multi-stage pipelines, with the
contraction-specific mappings applied only when the pattern classifier
(\S\ref{sec:dag}) detects them.
\texttt{tile(i, j, $\Tm$, $\Tn$)} sets the L1 tile dimensions;
\texttt{split(r, ro, ri, $\Tk$)} on a reduction dimension yields the
reduction tile (and, for contraction ops such as GEMM, \texttt{mmul}
register blocking);
\texttt{parallel} on a spatial loop sets the core count and tile
distribution;
\texttt{reorder} controls loop nesting and DMA access patterns;
\texttt{vectorize} triggers vector lowering through the AIEVec dialect
(\texttt{aievec.matmul} for contractions, elementwise/reduction
\texttt{aievec} ops otherwise);
\texttt{compute\_root} marks a \texttt{Func} as its own dataflow worker
(joined to others by streaming channels), while \texttt{compute\_at}
nests a producer into its consumer's stage.

For performance tuning, three optional NPU-specific directives are
available.
\texttt{aie\_dataflow()} attaches per-channel buffer depths, input
layout (row- or column-major), and the L2 staging factor $\sfac$ to a
\texttt{Func}; defaults (double-buffered inputs, single-buffered
output, row-major, $\sfac{=}1$) apply otherwise, and the mechanics are
described in \S\ref{sec:dataflow-gen}.
\texttt{aie\_fuse\_with(g)} attaches a sibling \texttt{Func} to the same
AIE tile, merging the two stages.
This is useful when two or more kernels are individually
compute-light: fusing them onto one tile removes the inter-tile
DMA between them.
\texttt{aie\_kernel(path)} attaches a hand-optimized C++ microkernel via
the emitted MLIR's \texttt{link\_with} attribute.
The autoscheduler (\S\ref{sec:autoscheduler}) emits all three through
the same API.

\suppressfloats[t]
\begin{table}[htb]
\centering
\small
\caption{Halide schedule directives and the AIE parameters they drive.}
\label{tab:directives}
\Description{Table showing how standard Halide directives map to
  AIE hardware parameters automatically.}
\begin{tabular}{@{}lp{4.6cm}@{}}
\toprule
\textbf{Halide directive} & \textbf{Derived AIE parameter} \\
\midrule
\texttt{.tile(i,j,$\Tm$,$\Tn$)} &
  L1 tile dims; channel buffer sizes \\
\texttt{.split(r,ro,ri,$\Tk$)} &
  Reduction tile; \texttt{mmul} blocking (contractions) \\
\texttt{.vectorize(loop)} &
  \texttt{aievec} lowering (\texttt{.matmul} for contractions) \\
\texttt{.parallel(loop)} &
  Core count $\Cmax$; tile distribution \\
\texttt{.reorder()} &
  Loop nesting; DMA access patterns \\
\texttt{.compute\_root()} &
  Stage boundary: own worker (\texttt{.compute\_at} nests into consumer) \\
\midrule
\multicolumn{2}{@{}l}{\textit{Optional (expert tuning):}} \\
\texttt{aie\_dataflow()} &
  buffer depths, L2 staging factor, data layout \\
\texttt{aie\_fuse\_with(f)} &
  Stage fusion: co-locate on one tile (removes inter-tile DMA) \\
\texttt{aie\_kernel(path)} &
  Hand-optimized kernel object \\
\bottomrule
\end{tabular}
\end{table}

\subsection{Recovering from Lowered IR}
\label{sec:dag}

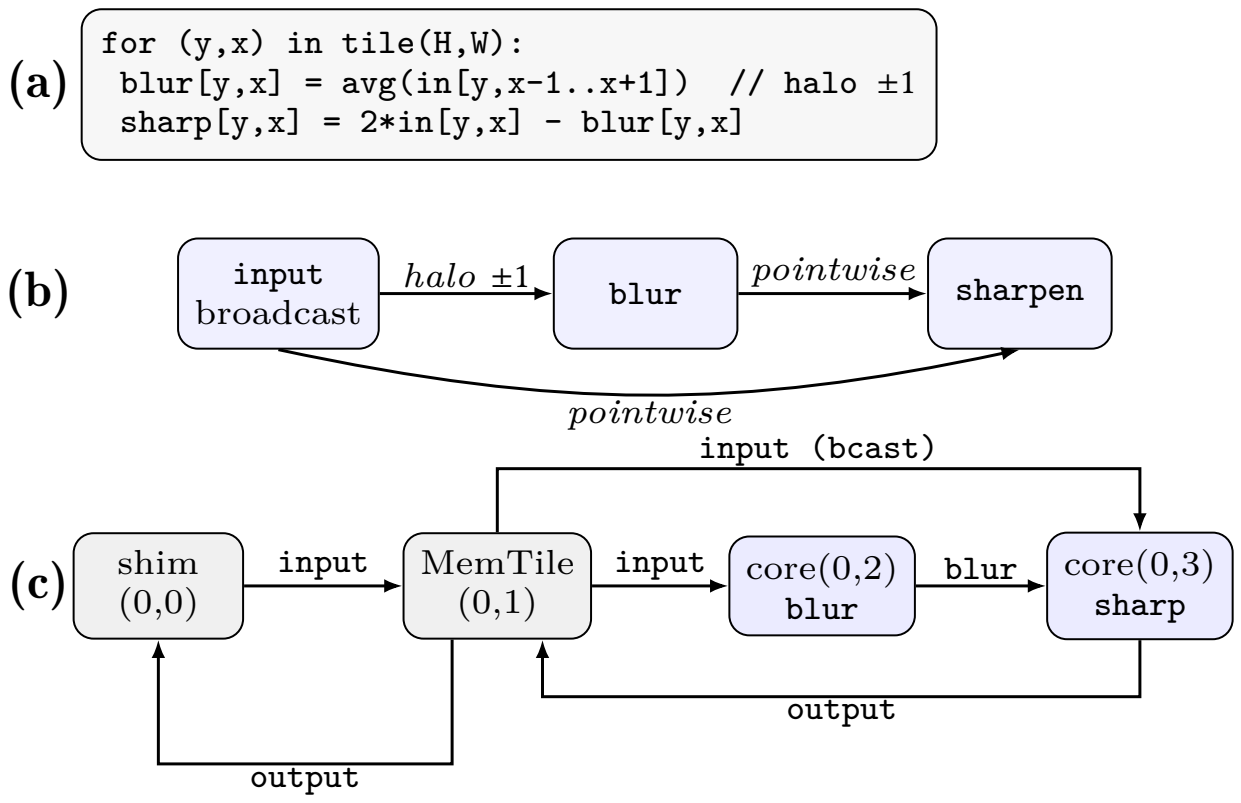
\begin{figure}[t]
\centering
\tikzfig[\columnwidth]{% Edge labels ride directly on the edge they annotate: forward-edge labels are
% attached to their path (just above the arrow, inside the inter-box gap), and
% routed return/broadcast labels sit just off their routed segment.  Box
% spacing is chosen so every label fits in the gap and occludes no outline.
\begin{tikzpicture}[
  font=\footnotesize,
  ir/.style={draw, rounded corners, align=left, fill=black!3,
    inner sep=4pt, font=\ttfamily\scriptsize},
  dnode/.style={draw, rounded corners, minimum width=1.3cm,
    minimum height=0.78cm, align=center, fill=blue!6, font=\scriptsize},
  tile/.style={draw, rounded corners, minimum width=1.2cm,
    minimum height=0.66cm, align=center, font=\scriptsize},
  ff/.style={-{Latex[length=1.3mm]}, semithick},
  lbl/.style={font=\scriptsize\itshape, inner sep=1pt},
  clbl/.style={font=\ttfamily\scriptsize, inner sep=1pt}]

% ---- (a) bounds-inferred IR ----
\node[font=\bfseries] (la) at (-4.0,0) {(a)};
\node[ir, anchor=west] (ir) at (-3.7,0) {%
  for (y,x) in tile(H,W):\\
  \ blur[y,x] = avg(in[y,x{-}1..x{+}1])\ \ // halo $\pm1$\\
  \ sharp[y,x] = 2*in[y,x] - blur[y,x]};

% ---- (b) recovered DAG (input broadcast, with per-edge access patterns) ----
\node[font=\bfseries] (lb) at (-4.0,-1.48) {(b)};
\node[dnode] (in)    at (-2.3,-1.48) {\texttt{input}\\broadcast};
\node[dnode] (blur)  at (0.30,-1.48) {\texttt{blur}};
\node[dnode] (sharp) at (2.95,-1.48) {\texttt{sharpen}};
% Access-pattern labels sit on their own edge, just above the arrow.
\draw[ff] (in)   -- node[lbl,above] {halo $\pm1$} (blur);
\draw[ff] (blur) -- node[lbl,above] {pointwise}   (sharp);
% Broadcast edge: input also feeds sharpen directly.
\draw[ff] (in.south) to[bend right=12]
  node[lbl,below] {pointwise} (sharp.south);

% ---- (c) emitted AIE dataflow from exact artefact lowering ----
\node[font=\bfseries] (lc) at (-4.0,-3.55) {(c)};
% Tile spacing leaves each inter-tile gap wide enough for its edge label.
\node[tile,fill=black!6] (shim) at (-3.15,-3.55) {shim\\(0,0)};
\node[tile,fill=black!6] (mt)   at (-0.75,-3.55) {MemTile\\(0,1)};
\node[tile,fill=blue!8]  (c2)   at (1.55,-3.55)  {core(0,2)\\\texttt{blur}};
\node[tile,fill=blue!8]  (c3)   at (3.80,-3.55)  {core(0,3)\\\texttt{sharp}};
% Forward-edge labels sit on their arrow, inside the inter-tile gap.
\draw[ff] (shim.east) -- node[clbl,above] {input} (mt.west);
\draw[ff] (mt.east)   -- node[clbl,above] {input} (c2.west);
\draw[ff] (c2.east)   -- node[clbl,above] {blur}  (c3.west);
% Broadcast: the input is DMA'd from L3 exactly once (shim->MemTile), then
% the MemTile serves both consumers from one multi-consumer ObjectFIFO.
% Routed above the label band so it crosses no tile and no label.
\draw[ff] (mt.north) -- ++(0,0.45) -| (c3.north);
\node[clbl,anchor=south] at (1.525,-2.74) {input (bcast)};
% Sharpen result returns on two separately staged, non-crossing paths:
% core L1 -> MemTile L2, then MemTile L2 -> shim/L3.  The two paths meet the
% MemTile at horizontally offset points so neither arrow overlaps the other.
\draw[ff] (c3.south) -- ++(0,-0.40) -| ([xshift=3.2mm]mt.south);
\node[clbl,anchor=north] at (1.69,-4.31) {output};
\draw[ff] ([xshift=-3.2mm]mt.south) -- ++(0,-0.88) -| (shim.south);
\node[clbl,anchor=north] at (-2.11,-4.79) {output};
\end{tikzpicture}}
\caption{Reconstructing and lowering the blur$\rightarrow$sharpen
  pipeline of Listing~\ref{lst:halide-blur-sharpen}:
  (a)~bounds-inferred loop nest with the $\pm1$ halo;
  (b)~recovered DAG (\texttt{input} broadcast to both stages, with
  halo and pointwise access patterns); (c)~emitted AIE dataflow on
  one column---one \texttt{aie.core} per stage and five
  \texttt{aie.objectfifo}s: the input is read from L3 once and
  broadcast at the MemTile to both consumers via a single
  multi-consumer ObjectFIFO, over linked
  L3$\leftrightarrow$L2$\leftrightarrow$L1 staging.}
\Description{Three stacked panels showing, top to bottom, the
  bounds-inferred loop nest for the blur-to-sharpen pipeline, the
  recovered producer-consumer graph with input broadcast and halo
  access, and the emitted AIE dataflow with shim and memory tiles,
  one core per stage, one broadcast input path, and one output path.}
\label{fig:e2e}
\end{figure}

Halide's lowering flattens the producer--consumer structure into
nested loops and buffer allocations, dissolving the stage
boundaries, dependence edges, \emph{and} the schedule parameters a
spatial mapping needs.
\aiehalide{} intercepts that lowered function once and recovers both in
the two phases of Algorithm~\ref{alg:dag}.\footnote{%
  One-to-one with \texttt{CodeGen\_AIE\_MLIR::compile}:
  \textsc{InferSchedule} is \texttt{analyze\_schedule\_from\_ir};
  \textsc{ReconstructDAG} is \texttt{extract\_from\_lowered\_func}
  (nodes, edges, and halos via \texttt{analyze\_access\_patterns})
  then \texttt{detect\_dataflow\_patterns} (edge classification).}
\textsc{InferSchedule} walks the loop nest for tile sizes, reduction
axes, parallelization extent, core count, and any \texttt{aie\_*}
overrides.
ReconstructDAG then takes the realized \texttt{Func} stages as nodes
$V$ and adds an edge $e : p \rightarrow c$ whenever stage $c$ reads
producer $p$, with $\mathit{halo}(e)$ the min/max offsets of $c$'s
accesses to $p$.
A last pass labels each edge with an ObjectFIFO pattern
(point-to-point, broadcast, split, join, stencil).
Together with $\Theta$'s reduction axes, that labeling selects the
workload's multi-core distribution---elementwise, multi-stage
pipeline, reduction, or tiled contraction---detailed in
\S\ref{sec:dataflow-gen}.
The emitter (\S\ref{sec:dataflow-gen}) consumes $(V,E)$ in memory;
the autoscheduler (\S\ref{sec:autoscheduler}) consumes $\Theta$ by
writing schedule directives that the same intercept reads back.
Figure~\ref{fig:e2e} traces the DAG half end to end for the
blur$\to$sharpen pipeline of Listing~\ref{lst:halide-blur-sharpen}.

\begin{algorithm}[t]
\footnotesize
\DontPrintSemicolon
\caption{RecoverFromLoweredIR}
\label{alg:dag}
\KwIn{lowered Halide function $F$ (after bounds inference;
  buffer accesses kept multi-dimensional)}
\KwOut{schedule $\Theta$, nodes $V$, edges $E$} \tcp{Phase 1: InferSchedule}
$\Theta \gets \textsc{InferSchedule}(F)$\tcp*[r]{tiles, reduction axes, cores, \texttt{aie\_tile\_size}/\texttt{aie\_cores}}\tcp{Phase 2: ReconstructDAG}
$V \gets$ realized \texttt{Func} stages of $F$\;
$E \gets \emptyset$\;
\ForEach{producer $p \in V$ read by consumer $c \in V$}{
  add edge $e : p \rightarrow c$ to $E$\;
  $\mathit{halo}(e) \gets \textsc{AccessWindow}(c,p)$\;
}
\ForEach{$e \in E$}{
  $\mathit{class}(e) \in \{\textsf{p2p},\textsf{broadcast},
    \textsf{split},\textsf{join},\textsf{stencil}\}$\;
}
\Return $(\Theta,V,E)$\;
\end{algorithm}

\paragraph{Why the lowered IR.}
\aiehalide{} intercepts in a narrow window: after bounds inference,
but before storage flattening.  Bounds inference has already
materialized the per-tile regions, halos, and L1/L2 working-set sizes
that the hard capacity constraints of \S\ref{sec:autoscheduler} need;
storage flattening has not yet collapsed buffers to one-dimensional
accesses, so the multi-dimensional indices that DMA descriptors and
layout selection require are still intact.  Intercepting earlier would
forgo bounds inference; intercepting later would force the graph to be
rebuilt from flattened one-dimensional loops.

\subsection{Dataflow Emission}
\label{sec:dataflow-gen}

\paragraph{Mapping DAG to dataflow MLIR.}
A unified graph builder emits dataflow MLIR through a direct
correspondence: each materialized \texttt{Func} becomes an
\texttt{aie.tile} + \texttt{aie.core} pair; each
inter-core edge becomes an \texttt{aie.objectfifo} streaming
channel whose per-slot size follows the tile dimensions and depth
follows the schedule's buffer depth $\delta$ (1 or~2; defaults in the
next paragraph).  Host edges are staged as linked
L3$\leftrightarrow$L2 and L2$\leftrightarrow$L1 ObjectFIFOs, with
the L3 transfer programmed by an
\texttt{aiex.npu.dma\_memcpy\_nd} op using multi-dimensional
strided access.

\begin{figure}[!b]
\centering
\tikzfig{\begin{tikzpicture}[
    cell/.style={draw=gray!75!black, line width=0.45pt,
                 minimum size=0.55cm, inner sep=0pt,
                 font=\fontsize{6}{7}\selectfont\sffamily},
    memtile/.style={draw=gray!75!black, fill=yellow!18,
                    line width=0.45pt,
                    minimum width=0.55cm, minimum height=0.45cm,
                    inner sep=0pt,
                    font=\fontsize{5.5}{6.5}\selectfont\sffamily},
    lbl/.style={font=\scriptsize\sffamily},
    slbl/.style={font=\fontsize{6.5}{7.5}\selectfont\sffamily},
    arr/.style={->, >=stealth, gray!70, line width=0.55pt},
    bcarr/.style={->, >=stealth, line width=0.8pt},
    dashedline/.style={gray!90!black, densely dashed, line width=0.45pt},
]

% Coordinate setup:
%   cell size = 0.55, T_k slice width = 0.55 (matched for visual balance)
%   AIE array: cell (r,c) at (c*0.55, -r*0.55), spans x=-0.275..1.925
%   y=0.275..-1.925.
%   A: width = 4*T_k = 2.20 cm, on left, x = -2.80..-0.60
%   B: height = 4*T_k = 2.20 cm, on top, y = 0.55..2.75

% =================================================================
% AIE compute tile array (4x4): each cell is a compute tile.
% =================================================================
\foreach \r/\rc in {0/red!18, 1/orange!18, 2/green!18, 3/yellow!22} {
  \foreach \c in {0,1,2,3} {
    \node[cell, fill=\rc]
      at ({\c*0.55}, {-\r*0.55})
      {$C_{\r\c}$};
  }
}

% =================================================================
% Matrix A (left): 4 row bands aligned with array rows.
% Each band has 4 T_k slices marked by vertical dashed lines.
% =================================================================
\foreach \i/\rc in {0/red!28, 1/orange!28, 2/green!28, 3/yellow!32} {
  \fill[\rc] (-2.80, {-\i*0.55+0.275}) rectangle (-0.60, {-\i*0.55-0.275});
  \draw[gray!75!black, line width=0.45pt]
    (-2.80, {-\i*0.55+0.275}) rectangle (-0.60, {-\i*0.55-0.275});
  % A_i label in the leftmost K-slice (avoids dashed-line collisions)
  \node[slbl] at (-2.525, {-\i*0.55}) {$A_{\i}$};
}
% Outline
\draw[gray!75!black, line width=0.7pt]
  (-2.80, 0.275) rectangle (-0.60, -1.925);
% Vertical T_k slice boundaries (3 internal dashed lines)
\foreach \k in {1,2,3} {
  \draw[dashedline]
    ({-2.80+\k*0.55}, 0.275) -- ({-2.80+\k*0.55}, -1.925);
}
% T_m brace: LEFT of A (mirrored — apex points right toward A)
\draw[decorate, decoration={brace, amplitude=2.5pt, mirror}]
  (-2.85, 0.275) -- (-2.85, -0.275)
  node[midway, left, slbl, xshift=-1.5pt] {$\Tm$};
% T_k brace: TOP of A (above one K-slice)
\draw[decorate, decoration={brace, amplitude=2.5pt}]
  (-2.80, 0.32) -- (-2.25, 0.32)
  node[midway, above, slbl, yshift=1.5pt] {$\Tk$};
% A title (above T_k)
\node[lbl, anchor=south] at (-1.70, 0.50) {\textbf{A}\,($M{\times}K$)};

% =================================================================
% Matrix B (top): 4 column bands aligned with array columns.
% Each band has 4 T_k slices marked by horizontal dashed lines.
% =================================================================
\foreach \j/\bc in {0/blue!28, 1/purple!22, 2/magenta!22, 3/teal!28} {
  \fill[\bc] ({\j*0.55-0.275}, 0.55) rectangle ({\j*0.55+0.275}, 2.75);
  \draw[gray!75!black, line width=0.45pt]
    ({\j*0.55-0.275}, 0.55) rectangle ({\j*0.55+0.275}, 2.75);
  % B_j label in the top K-slice
  \node[slbl] at ({\j*0.55}, 2.475) {$B_{\j}$};
}
% Outline
\draw[gray!75!black, line width=0.7pt]
  (-0.275, 0.55) rectangle (1.925, 2.75);
% Horizontal T_k slice boundaries (3 internal dashed lines)
\foreach \k in {1,2,3} {
  \draw[dashedline]
    (-0.275, {0.55+\k*0.55}) -- (1.925, {0.55+\k*0.55});
}
% T_n brace: TOP of B
\draw[decorate, decoration={brace, amplitude=2.5pt}]
  (-0.275, 2.80) -- (0.275, 2.80)
  node[midway, above, slbl, yshift=1.5pt] {$\Tn$};
% T_k brace: LEFT of B (one K-slice height); shifted further left
% so the brace apex stays clear of B's left edge.  Mirrored so the
% brace opens toward B, matching the T_m brace on A (vertex to label).
\draw[decorate, decoration={brace, amplitude=2.5pt, mirror}]
  (-0.45, 2.75) -- (-0.45, 2.20)
  node[midway, left, slbl, xshift=-1.5pt] {$\Tk$};
% B title (above T_n)
\node[lbl, anchor=south] at (0.825, 2.95) {\textbf{B}\,($K{\times}N$)};

% =================================================================
% Broadcast arrows: A_i -> row i; B_j -> col j.
% =================================================================
\foreach \i/\rc in {0/red!60!black, 1/orange!60!black,
                    2/green!60!black, 3/yellow!50!black} {
  \draw[bcarr, color=\rc]
    (-0.60, {-\i*0.55}) -- (-0.275, {-\i*0.55});
}
\foreach \j/\bc in {0/blue!60!black, 1/purple!60!black,
                    2/magenta!60!black, 3/teal!60!black} {
  \draw[bcarr, color=\bc]
    ({\j*0.55}, 0.55) -- ({\j*0.55}, 0.275);
}

% =================================================================
% L2 MemTile row: single rectangle aligned with the array's left/right
% boundaries (x=-0.275 to 1.925), with dashed vertical sub-divisions
% indicating one MemTile per column.
% =================================================================
\fill[yellow!18] (-0.275, -2.775) rectangle (1.925, -2.325);
\draw[gray!75!black, line width=0.7pt]
  (-0.275, -2.775) rectangle (1.925, -2.325);
% Dashed vertical lines: 3 internal lines for 4 sub-areas
\foreach \k in {1,2,3} {
  \draw[gray!90!black, densely dashed, line width=0.45pt]
    ({-0.275+\k*0.55}, -2.775) -- ({-0.275+\k*0.55}, -2.325);
}
% Label to the LEFT of the rectangle (2 lines), with a brace pointing
% from the rectangle's left edge toward the label.  Mirrored so the
% brace opens toward the MemTiles, matching T_m/T_k (vertex to label).
\draw[decorate, decoration={brace, amplitude=2.5pt, mirror}]
  (-0.45, -2.325) -- (-0.45, -2.775);
\node[font=\fontsize{6}{7}\selectfont\sffamily,
      anchor=east, align=right]
  at (-0.55, -2.55)
  {L2 MemTiles:\\$A_c, B_c{\times}\sigma$ staged};
% L2 -> L1 arrows (input flow upward; one per column)
\foreach \c in {0,1,2,3} {
  \draw[arr] ({\c*0.55}, -2.325) -- ({\c*0.55}, -1.925);
}

% =================================================================
% DRAM (L3) bar, spanning array width.
% =================================================================
\node[draw=gray!75!black, fill=gray!12, line width=0.5pt,
      minimum width=2.40cm, minimum height=0.34cm,
      font=\scriptsize\sffamily]
  (dram) at (0.825, -3.20) {DRAM~(L3)};
\draw[arr] (0.825, -3.03) -- (0.825, -2.775);

\end{tikzpicture}}
\caption{Output-stationary GEMM mapping (shown for $4{\times}4$).
  Each cell is a compute tile (L1) that accumulates the matrix-C
  tile $C_{rc}$ as row band $A_r$ broadcasts horizontally and
  column band $B_c$ broadcasts vertically.  L2 MemTiles (one per
  column) stage $\sigma$ K-slices ($A_c, B_c{\times}\sigma$) for
  sustained DRAM throughput; dashed lines inside $A$ and $B$ mark
  $T_k$ slice boundaries.}
\label{fig:gemm-dist}
\Description{GEMM mapping diagram. Matrix A on the left split into four
  row bands; Matrix B on top split into four column bands; each band
  has internal dashed lines marking T_k slice boundaries. A 4x4 grid
  of compute tiles labeled C_00 to C_33 sits in the center, with
  broadcast arrows from A row bands and B column bands. Below the
  array, a row of L2 MemTiles stages sigma K-slices of A and B per
  column, and DRAM is at the bottom.}
\end{figure}
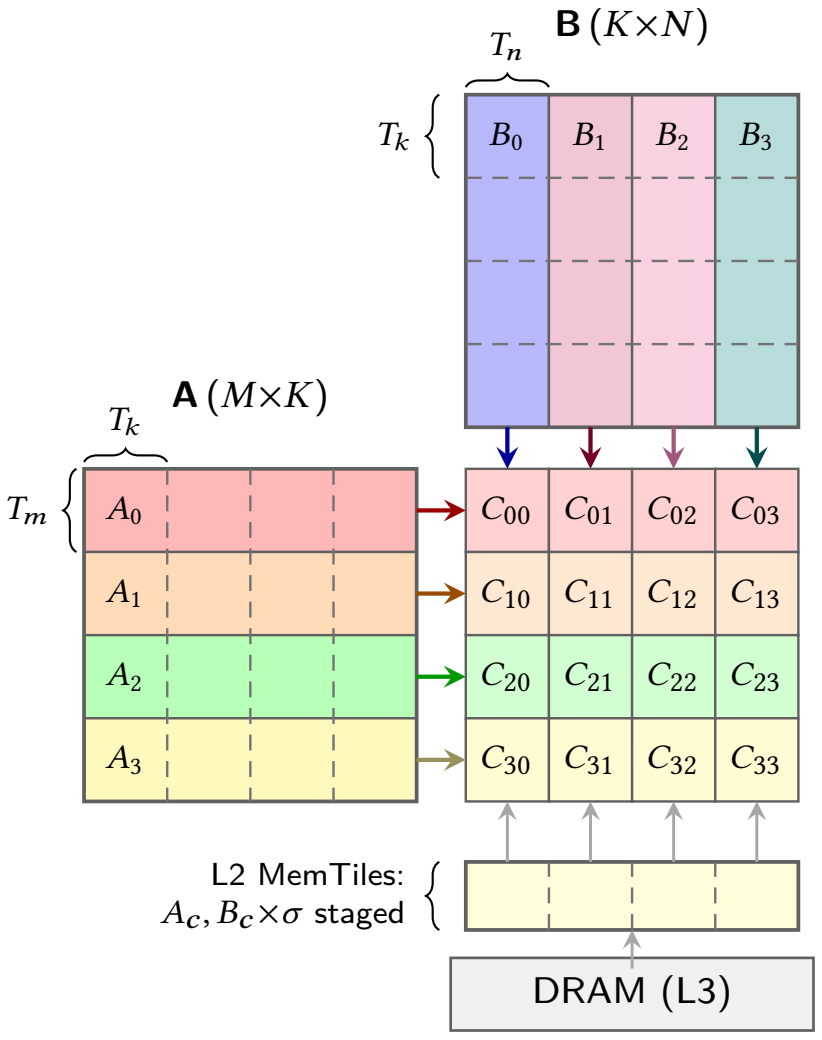

\paragraph{Multi-core distribution.}
The DAG-to-core mapping is derived from the
schedule---\texttt{parallel} loops, reduction variables, and
the index expressions on each producer--consumer edge; the four cases
below cover every operator class our test suite exercises.
\begin{enumerate}[label=\textbf{(\arabic*)}, leftmargin=2em, itemsep=2pt, topsep=2pt, parsep=0pt]
\item \textbf{Elementwise} (no reduction): a parallelized output
dimension partitions output tiles across cores round-robin; each core
reads its own input slice with no inter-core traffic.
\item \textbf{Multi-stage pipelines} (e.g., the unsharp-mask chain
$\text{blur} \to \text{difference} \to \text{sharpen}$): each
\texttt{Func} node is assigned to one or more cores and
producer$\to$consumer DAG edges become \texttt{aie.objectfifo}
streaming channels; \texttt{aie\_fuse\_with()} optionally places
a producer--consumer pair on the same AIE tile, eliminating
inter-tile DMA.
\item \textbf{Reductions with parallel output} (e.g., softmax,
layernorm, row-wise normalization): the parallelized output axis
partitions output slices across cores; each core computes its slice's
reduction independently, with no inter-core data movement during the
reduction, and per-core results land in their respective output
positions through DMA writeback at the correctly assigned offsets---no
explicit combine stage is required.
\item \textbf{Tiled contractions} (GEMM-class, parallel output
\emph{and} reduction): the parallelized output axes induce an
\emph{output-stationary} 2D distribution
(Figure~\ref{fig:gemm-dist}).
The core at grid position $(r, c)$ holds output tile
$C_{rc}$ ($\Tm \times \Tn$) resident in L1 throughout the K-reduction;
A tiles ($\Tm \times \Tk$) are broadcast across the cores in grid row
$r$ and B tiles ($\Tk \times \Tn$) across the cores in grid column
$c$, so each core accumulates
$C_{rc} = \sum_k A_{rk} \cdot B_{kc}$ as A and B tiles stream in.
\end{enumerate}

\paragraph{Buffer depths and L2 staging.}
Each streaming channel gets a default buffer depth $\delta$ from its
access pattern---stencils use the stencil window plus one slot, GEMM
defaults to double-buffered inputs and a single-buffered output
($\dA = \dB = 2$, $\dC = 1$); \texttt{aie\_dataflow()} or the
autoscheduler emits explicit overrides.
The L2 staging factor $\sfac$ acts one level up: each shim-DMA
descriptor batches $\Kmt = \sfac \cdot \Tk$ K-slices into a single
DRAM$\to$L2 transfer, amortizing per-transfer setup overhead at the
cost of L2 footprint, bounded by the 512\,KB MemTile capacity per
column.
Both $\delta$ and $\sfac$ trade L1/L2 occupancy against larger tile
dimensions; the autoscheduler explores this trade-off as part of the
search space (\S\ref{sec:autoscheduler}).

\paragraph{Layout transformation via 4D DMA descriptors.}
\label{sec:dma-layout}
A core contribution of the compiler is realizing data-layout
reformats as \emph{DMA descriptor configurations}, offloading the
rearrangement entirely onto the DMA engine.
Each MemTile DMA descriptor exposes up to four \texttt{(size, stride)}
pairs through the \texttt{dimensionsToStream} attribute
(\texttt{AIEDeviceModel::DMA\_NDIMS{=}4}), describing how \emph{any}
operand is walked from L2 and deposited into L1.

Reordering that walk is what selects an operand's layout: a row- vs.\
column-major choice is a permutation of the \texttt{(size, stride)}
pairs, not a transpose kernel.  In the GEMM running example this is
what flips matrix~$B$ between contiguous-$j$ and contiguous-$k$, but the same
descriptor reorder applies to any operand of any operator.  For
contraction kernels a four-dimensional walk additionally produces the
\emph{block-interleaved layout} that \texttt{aievec.matmul}'s register
tiling expects; elementwise and reduction kernels reuse the same
machinery with a simpler, lower-dimensional walk.
Every such reformat is derived from the Halide schedule (and, for
contractions, the selected \texttt{mmul} shape) and incurs \emph{no
compute-side cost}---the rearrangement happens \emph{during} the
L2$\to$L1 stream, ahead of the broadcast to the compute rows.
Prior NPU and spatial-accelerator work typically dedicates compute
passes (or pre-processing on the host) to such layout reformats; here
they reduce to descriptor configuration alongside everything else the
dataflow path emits.
Most of these schedule choices stay within the dataflow path; the
kernel and host paths see only a small subset, a locality we quantify
in \S\ref{sec:hw-portability} (Table~\ref{tab:locality}).

\subsection{Compute Kernel Compilation}
\label{sec:kernels}

Compute kernels reach AIE tiles through two paths
(Figure~\ref{fig:flow}): the default \emph{auto-generated path}
lowers Halide expressions through linalg, transform, and AIEVec to
LLVM IR; an \emph{external-kernel path} attaches a hand-tuned C++
kernel via \texttt{aie\_kernel(path)} where hand tuning still wins.

\paragraph{Auto-generated kernels.}
\label{sec:autogen-kernels}
When no external kernel is specified, the compiler derives an MLIR
kernel directly from Halide IR\@.  For contractions,
\texttt{AIEAutoTransform} emits a register-tiled
\texttt{vector.contract} kernel that \texttt{aie-opt} lowers to
\texttt{aievec.matmul}; for elementwise and reduction stages it
emits \texttt{affine}/\texttt{memref} loops that lower through
the standard AIEVec pipeline.  \texttt{convert-aievec-to-llvm} then
lowers this AIEVec output to the LLVM dialect, \texttt{aie-translate}
emits LLVM~IR, and Peano~\cite{llvm-aie} compiles it to per-core ELF.
Two cases still rely on external
kernels for peak throughput: GEMM contractions on harder tile
choices, where the register-tiling heuristic (used to minimise
vector loads/stores) leaves a gap to hand-tuned
\texttt{aie::mmul}; and reductions with transcendentals
(\texttt{softmax}, \texttt{gelu}), where AIEVec lowering of
\texttt{exp}/reciprocal and \texttt{ups}/SRS (upshift/
shift-round-saturate) on second-generation tiles is incomplete.
These cases link standard \texttt{aie\_kernels} from
\texttt{mlir-aie}~\cite{mlir-aie}; closing the gaps is active work.
Dataflow and tiling are decoupled from kernel generation: attaching
a hand-tuned kernel to the same autoscheduled tiling recovers the
headline peaks, which pins the residual gap to vector-microkernel
generation, not the tiling itself.

\paragraph{External kernels via \texttt{aie\_kernel}.}
This directive attaches a pre-compiled C++ kernel to a dataflow
node via the emitted MLIR's \texttt{link\_with} attribute; any
kernel matching the tile-sized \texttt{aie.objectfifo} interface
plugs in without changing the surrounding dataflow graph.  The headline GEMM numbers in
\S\ref{sec:eval} use C++ microkernels built from AIE-API
\texttt{aie::mmul} intrinsics---the same library that backs
IRON~\cite{iron} and Striking the Balance (StB)~\cite{strikingbalance}.

\paragraph{Data types, layout, and stability.}
Buffer declarations select the matching catalog \texttt{mmul} shape
for int8, int16, bf16, fp16, and mixed precision (e.g.,
int8$\times$int4; Table~\ref{tab:microkernel}).  Both paths
consume operands in whichever layout the dataflow DMA
descriptors established (\S\ref{sec:dma-layout}); no in-kernel
rearrangement is needed.  The kernel path itself responds only
to tile sizes $(\Tm, \Tn, \Tk)$ and the \texttt{mmul} shape
$\langle r, s, t \rangle$---buffer depths, the L2 staging factor,
layouts, core count, and tile-to-core mapping all stay in the dataflow
path.

\subsection{Host Code Generation}
\label{sec:host-code}

The host path emits a C++ XRT application directly from the
Halide pipeline's \texttt{Input<Buffer<T,N>>} and
\texttt{Output<Buffer<T,N>>} declarations together with the
runtime sequence emitted by the dataflow path; the user writes
no host code.  The application performs the standard XRT
sequence (load \texttt{xclbin}, allocate DRAM buffers, push the
runtime sequence to the shim controller, wait, read outputs
back), and \texttt{aiecc.py} co-emits the runtime-sequence
binding with the dataflow MLIR.  IRON requires the developer to
write this skeleton by hand and keep buffer sizes, types, and
the instruction-binary path in sync with a separate Python
design file (Listing~\ref{lst:iron-blur-sharpen}); here the
host binary tracks the dataflow automatically.  Because it
depends only on I/O dimensions, an autoscheduler sweep reuses
one host binary across hundreds of schedule candidates.

\subsection{Cross-Generation Portability}
\label{sec:hw-portability}

\paragraph{The device model abstraction.}
A centralized \texttt{AIEDeviceModel} encodes all per-generation
hardware parameters (tile grid, L1/L2 capacities, DMA channel
counts, vector width, microkernel shapes); the compiler reads it
when emitting dataflow MLIR and selecting microkernel
intrinsics, leaving the Halide source unchanged.  The same
generator targets XDNA (AIE2, $4{\times}5$) and XDNA\,2 (AIE2P,
$4{\times}8$); Table~\ref{tab:hw-contrast} lists the parameters
that change between generations.

\begin{table}[htb]
\centering
\small
\caption{Hardware parameters across AIE generations.
  The compiler updates \texttt{AIEDeviceModel} once per target.}
\label{tab:hw-contrast}
\Description{Table contrasting AIE2 and AIE2P hardware parameters.}
\begin{tabular}{@{}lll@{}}
\toprule
\textbf{Parameter} & \textbf{AIE2 (XDNA)} & \textbf{AIE2P (XDNA\,2)} \\
\midrule
Compute tiles      & 4 col $\times$ 4 row  & 8 col $\times$ 4 row \\
\texttt{mmul} bf16 & $\langle 4,8,4 \rangle$ & $\langle 4,8,8 \rangle$ \\
\texttt{mmul} i16  & $\langle 4,4,4 \rangle$ & $\langle 4,4,8 \rangle$ \\
\texttt{mmul} i8   & $\langle 4,8,8 \rangle$ & $\langle 8,8,8 \rangle$ \\
MACs/cyc (i8)      & 256                    & 512 \\
Accum.\ width      & 512-bit               & 2048-bit \\
\bottomrule
\end{tabular}
\end{table}

\paragraph{Why this is cheap --- schedule-decision locality.}
Most schedule decisions stay within the dataflow path
(Table~\ref{tab:locality}); the kernel path responds only to tile
sizes and the \texttt{mmul} shape.
The host path is independent of schedule, depending only on the
problem's I/O dimensions.  A generation change therefore touches the device
model and dataflow path while leaving the kernel scaffolding and
host application untouched.  An autoscheduler sweep of hundreds
of candidates likewise re-emits only the dataflow MLIR and
reuses one compiled kernel binary.

\begin{table}[htb]
\centering
\small
\caption{Schedule-decision locality across compilation paths.
  Most schedule choices localize to the dataflow path, leaving the
  kernel and host paths largely stable across schedules and across
  AIE generations.
  $^{\dagger}$Input layout normally stays in the dataflow path: a 4D DMA
  descriptor performs $B$'s column-major reformat during the
  L2$\to$L1 stream (\S\ref{sec:dma-layout}), so the compute kernel is
  layout-agnostic.  It reaches the kernel path only when that reformat
  is instead folded into the kernel, which then reads $B$ in
  column-major order directly.}
\label{tab:locality}
\Description{Table showing which compilation path is affected by each
  schedule decision: most decisions affect the dataflow path; only
  tile sizes and mmul shape reach the kernel path; the host path is
  unaffected.}
\begin{tabular}{@{}lccc@{}}
\toprule
\textbf{Schedule choice} & \textbf{Dataflow} & \textbf{Kernel} & \textbf{Host} \\
\midrule
Tile sizes $(\Tm, \Tn, \Tk)$ & $\checkmark$ & $\checkmark$ & --- \\
Buffer depths $(\dA, \dB, \dC)$ & $\checkmark$ & --- & --- \\
Input data layout & $\checkmark$ & ($\dagger$) & --- \\
L2 staging factor $\sfac$ & $\checkmark$ & --- & --- \\
\texttt{mmul} shape $\langle r,s,t \rangle$ & --- & $\checkmark$ & --- \\
Core count $C$ & $\checkmark$ & --- & --- \\
Tile-to-core mapping & $\checkmark$ & --- & --- \\
\bottomrule
\end{tabular}
\end{table}

\paragraph{Cost comparison.}
Adding a new AIE generation requires ${\sim}20$ lines of
device-model updates---$O(1)$ per generation---versus $O(K)$
for library-based approaches, where each of $K$ operators must
be rewritten for the new intrinsic shapes, register layouts, and
data-packing rules (typically 50--200 lines per kernel).
Even high-level APIs that use template metaprogramming to lift
abstractions above raw intrinsics still require library authors to
add new datatypes and tune for each new NPU
(\S\ref{sec:beyond-gemm}).
Factoring this work into one place is what makes the
\emph{single-source two-generation} claim sustainable in
practice.

\section{NPU Autoscheduler}
\label{sec:autoscheduler}

The autoscheduler casts NPU scheduling as constrained
optimization.  It searches a parameter space (tile sizes,
core counts, buffer depths, layouts, etc.); rejects points
that violate hard hardware limits (L1 capacity, vector
alignment, DMA channel budgets, etc.); and scores the
survivors with a small analytical model.  Hard constraints
eliminate enough of the space that what remains can be scored
exhaustively.

Soft learned costs neither enforce compile-or-fail NPU limits nor
avoid an unavailable training corpus.  Hard-first pruning scores
59{,}694/120{,}960 GEMM candidates analytically in 150\,ms without
lowering; an NPU-specific learned model remains future work.

Each Halide pipeline is reduced to a loop-nest descriptor:
dimensions tagged by role (parallel, reduction, batch) and
buffers labeled with element width and dimension-access
patterns.  The search, hard constraints, cost model, and
schedule application all run against this descriptor without
branching on operation type.  The same code path handles
GEMM, Conv2D, elementwise maps, reductions (softmax,
layernorm), and multi-stage stencil pipelines; deeply fused
ML pipelines such as attention and FFN remain future work.

Two examples run through the rest of the section: GEMM and
softmax.  GEMM is compute-bound with a large search space and
reduction staging; softmax is DMA-bound, fused as a three-pass
kernel (max, exp, normalize), with no staging.  They exercise
complementary corners of the framework.

%% ----------------------------------------------------------------
\subsection{Search Space}
\label{sec:csp-formulation}

From the descriptor introduced above, the autoscheduler picks
six parameters:

\begin{enumerate}
\item \textbf{Tile sizes.}  For each parallel and reduction
  dimension, the tile factor that determines how much data each
  core works on per invocation.  GEMM: $\Tm$, $\Tk$, $\Tn$.
  Softmax: a single $T$ along the parallel dim.

\item \textbf{Core count and grid shape.}  How many compute
  tiles to use, arranged in $R{\times}S$ rows and columns.

\item \textbf{Buffer depths.}  Per channel: depth 1 (single)
  or 2 (ping-pong).  Double buffering enables DMA/compute
  overlap; single buffering frees L1 for larger tiles.

\item \textbf{L2 staging factor.}  For reductions, how many
  slices along the reduction dimension are pre-staged into L2
  per shim DMA transfer ($\sfac \in \{1, 2, 4, 8\}$, with
  $\sfac{=}1$ meaning no staging).

\item \textbf{Microkernel shape.}  $\langle r, s, t \rangle$
  selected from the catalog (Table~\ref{tab:microkernel}) by
  data type.

\item \textbf{Data layout and placement.}  Per operand:
  row-major vs.\ column-major.  Per tile assignment: contiguous
  vs.\ interleaved across cores.
\end{enumerate}

Table~\ref{tab:microkernel} lists the hardware
multiply-accumulate shapes supported on each device.
Restricting tile sizes to catalog-compatible shapes prunes
$3$--$5{\times}$ more candidates than unconstrained
enumeration.

\begin{table}[htb]
\centering
\caption{Microkernel shapes and throughput.}
\label{tab:microkernel}
\Description{Table listing mmul shapes for each data type on AIE2
  and AIE2P with MACs per cycle.}
\begin{tabular}{@{}lllrr@{}}
\toprule
\textbf{A$\times$B} & \textbf{AIE2} & \textbf{AIE2P} &
  \multicolumn{2}{c}{\textbf{MACs/cyc}} \\
  & $\langle r,s,t \rangle$ & $\langle r,s,t \rangle$
  & \textbf{AIE2} & \textbf{AIE2P} \\
\midrule
i16$\times$i16 & 4,4,4  & 4,4,8  &  64 & 128 \\
i8$\times$i8   & 4,8,8  & 8,8,8  & 256 & 512 \\
bf16$\times$bf16 & 4,8,4 & 4,8,8 & 128 & 256 \\
\bottomrule
\end{tabular}
\end{table}

Most combinations are infeasible.  Algorithm~\ref{alg:enumerate-prune}
shows the complete search skeleton.

\begin{algorithm}[t]
\footnotesize
\DontPrintSemicolon
\caption{EnumerateAndPrune}
\label{alg:enumerate-prune}
\KwIn{workload descriptor $D$ (dims tagged parallel/reduction; buffers
  tagged by element width and access pattern); device model $H$}
\KwOut{feasibility-ranked candidate list (top-1 emitted; remainder retained as fallbacks)}
$\mu \gets \textsc{Microkernel}(D.\mathit{dtype}, H)$\tcp*[r]{catalog lookup, not searched}
$A \gets \textsc{Axes}(D)$\tcp*[r]{per-dim tiles, grid, depths, layouts; $\sfac$ staging only if $D$ has a reduction dim}
$C \gets \textsc{Product}(A)$\;
$F \gets \{\, c \in C \mid \text{C1--C6}(c,D,H,\mu)\,\}$\;
\Return $\textsc{Sort}(F,\ \textsc{Cost}(\cdot,D,H,\mu))$\;
\end{algorithm}

The axis set $\textsc{Axes}(D)$ is derived entirely from the
descriptor---reduction staging ($\sfac$) and column-major repacking
appear only when $D$ carries a reduction dimension, and the
microkernel shape follows from the element type---so one skeleton
serves every operator without branching on operation identity.
Unlike Halide beam search (soft CPU cost) or TVM/Ansor (measured
trials), hard pruning precedes ranking; search never lowers candidates.

%% ----------------------------------------------------------------
\subsection{Search Space Pruning}
\label{sec:hard-constraints}

\begin{description}[leftmargin=0pt,labelsep=.4em,itemsep=4pt,font=\normalfont]

\item[C1.] \textbf{L1 capacity.}
All statically placed buffers must fit in 64\,KB.

\textit{GEMM:} with inputs $A$, $B$ and accumulator $C$,
\begin{equation}
\label{eq:l1}
\delta_A \cdot \Tm \Tk d \;+\;
\delta_B \cdot \Tk \Tn d \;+\;
\delta_C \cdot \Tm \Tn a \;\leq\; B_{\mathrm{L1}}
\end{equation}
where $d$ is the input element width, $a$ the accumulator
width, $\delta$ the buffer depth (1 or~2), and $B_{\mathrm{L1}}$
is 64\,KB minus stack and vector-alignment reserves.

\textit{Softmax:} three buffers --- input ($4T$ bytes,
double-buffered), output ($2T$), and f32 exp scratch ($4T$)
--- plus a 1\,KB stack reservation give
$10\,T + 1{,}024 \leq 65{,}536$, so $T \leq 6{,}451$, and the
largest power-of-two tile that fits is $T = 4{,}096$.

\item[C2.] \textbf{Vector alignment.}
Tile dimensions must be multiples of the microkernel or SIMD
alignment for the operation's compute shape.

\textit{GEMM:} for i8 with an $8{\times}8{\times}8$ mmul, $\Tm$,
$\Tk$, $\Tn$ must each be a multiple of~8.

\textit{Softmax:} the bf16 tile $T$ must be a multiple of~8;
candidates below the bf16 vector width (32~on XDNA, 64~on
XDNA\,2) are also dropped to avoid under-using the SIMD lanes.

\item[C3.] \textbf{Divisibility.}
The problem extent along each tiled dimension must be a
multiple of its tile size: $\Tm \mid M$, $\Tk \mid K$,
$\Tn \mid N$ for GEMM; $T \mid N$ for softmax.

\item[C4.] \textbf{Enough parallelism.}
The product of parallel-dimension tile counts must be at least
the core count $RS$: $(M/\Tm)(N/\Tn) \geq RS$ for GEMM;
$N/T \geq RS$ for softmax.

\item[C5.] \textbf{DMA channels.}
Each column has one MemTile with six MM2S
(memory-mapped-to-stream) and six S2MM
(stream-to-memory-mapped) channels.  For $r$ cores in a column
with $n_{\text{in}}$ inputs and one output (one input
distributed across cores, the rest broadcast), the MemTile uses
$r + n_{\text{in}}$ channels in each direction --- both must
stay within six, so $r \leq 6 - n_{\text{in}}$.  Apply per
column; treating it as a global cap leaves all but one column
idle.

\textit{GEMM:} with $n_{\text{in}} = 2$ (matrices $A$, $B$),
$r \leq 4$ --- exactly the four physical rows.

\textit{Softmax:} with $n_{\text{in}} = 1$, $r \leq 5$; the four
physical rows bind first.

\item[C6.] \textbf{L2 capacity.}
Staged buffers in each MemTile must fit within 75\% of its
512\,KB L2 ($\approx 384$\,KB), leaving room for control
structures.

\textit{GEMM:} the $A$ slice is split across $r$ rows
($r \cdot \Tm \cdot \Kmt$ elements total) and the $B$ slice
is broadcast ($\Tn \cdot \Kmt$ elements), where $\Kmt = \sfac \Tk$;
double-buffered:
\begin{equation}
2 d \cdot \Kmt \cdot (r \cdot \Tm + \Tn) \leq 384{,}000
\text{ bytes.}
\end{equation}
Non-staged schedules ($\sfac{=}1$, so $\Kmt{=}\Tk$) satisfy this trivially.

\textit{Softmax:} no reduction means no L2 staging; trivially
satisfied.

\end{description}

\vskip\medskipamount
\noindent Across C1--C6, 51\% of GEMM's 120{,}960 candidates
are rejected (\S\ref{sec:walkthrough-gemm}); all 168 softmax
candidates pass through (\S\ref{sec:walkthrough-softmax}).\footnote{%
  The search additionally drops candidates whose per-core kernel
  exceeds tile instruction memory (an IMEM check alongside C1--C4).
  On GEMM, C5's six-channel cap coincides with the four physical
  rows and is enforced at code generation, not while pruning
  additional candidates here.}
Pruning power scales with op complexity.

%% ----------------------------------------------------------------
\subsection{Cost Model}
\label{sec:analytical-cost}

Each surviving candidate is scored as the maximum of four time components, plus an overhead term:
\begin{equation}
\label{eq:cost}
T = \max\!\big(T_{\text{compute}},\;
  T_{\text{L2}\to\text{L1}},\;
  T_{\text{DRAM}},\;
  T_{\text{shim}}\big)
  + T_{\text{overhead}}
\end{equation}

\paragraph{Compute time.}
For GEMM, this is the number of microkernel calls per core
multiplied by their cycle cost.  For softmax, it covers three
passes over the tile (max-reduce, exp-and-sum, normalize), with
the exp lookup costing roughly $10\times$ a simple vector op.

\paragraph{DMA time (L2$\to$L1).}
Per-core bytes divided by calibrated sustained bandwidth
(48\,GB/s aggregate on XDNA\,2, 32\,GB/s on XDNA), including
strided/irregular transfers.
This is the bottleneck for softmax: each 512-element bf16 tile
moves 1\,KB in and 1\,KB out.

\paragraph{DRAM time.}
Total bytes moved from system memory, divided by DRAM bandwidth
(${\sim}40$\,GB/s on XDNA\,2).  For GEMM, reuse across the
reduction dimension reduces this; for softmax, every element is
read and written exactly once, so DRAM time scales linearly with
$N/C$.

\paragraph{SHIM time.}
Per-column DRAM traffic through the SHIM DMA channels.  Without
contention this matches $T_{\text{DRAM}}$; a 3\% penalty per
column beyond two captures shared memory-controller pressure
(${\sim}18\%$ at full XDNA\,2 deployment with eight columns).
C5 hard-caps six channels per direction per MemTile; dynamic NoC
arbitration between active routes is not modeled.

\paragraph{Overhead.}
Overhead has two parts: a per-tile-iteration cost (${\sim}3\,\mu$s
per tile on XDNA\,2, calibrated against hardware) and DMA
descriptor setup.  The total therefore scales with the number of
tile iterations.

The model picks out the \emph{bottleneck} for each candidate.
GEMM is compute-bound at large sizes and DMA-bound at small
sizes.  Softmax is always DMA-bound: the per-element work (three
passes, LUT-based exp) is cheaper than the memory transfer.

%% ----------------------------------------------------------------
\subsection{Walkthrough: GEMM}
\label{sec:walkthrough-gemm}

For a $4032{\times}4320{\times}4608$ i8 GEMM on XDNA\,2, the
search starts with 120{,}960 raw candidates over tile sizes,
core counts, per-channel buffer depths, and $\sfac$ staging
factors.  C1--C6 reject 51\%, leaving 59{,}694 to be scored.
Sequential search completes in 150\,ms on an AMD EPYC 9684X
(Zen 4 + 3D V-Cache) host, compiled with g++-13 in -O3.

Table~\ref{tab:gemm-candidates} shows the top-5 ranked
candidates.  All use 32~cores in $4{\times}8$ with $\Tm{=}144$,
$\Tn{=}192$ and a single-buffered output (freed L1 lets $\Tk$
go larger).  $\Tk$ ranges from 96 down to 48, $\sfac$ takes
$2$ or $4$, and rank~5 ping-pongs the input
buffer; measured latency spans 30\%.  Rank~1 wins because
$\sfac{=}2$ keeps DRAM traffic burst-friendly and $\Tk{=}96$
amortizes per-tile setup over more MACs; hardware confirms it
as the empirical best at 25.46\,TOPS.

Like TileLoom's~\cite{tileloom} pre-profiling stage, our feasible
list is analytically ranked; it preserves the measured top three
(Spearman $\rho{=}0.9$, Kendall $\tau{=}0.8$), picks the empirical best, and has
$1.4\times$ geometric-mean error.  Profiling remains future work.

\begin{table}[htb]
\centering\small
\caption{GEMM top-5 of 59{,}694 feasible candidates
  ($4032{\times}4320{\times}4608$ i8, XDNA\,2); all use
  $4{\times}8$ cores and $\Tm{\times}\Tn=144{\times}192$.}
\label{tab:gemm-candidates}
\Description{Table showing top 5 GEMM candidates ranked by
  predicted cost; all use 32 cores and 144x192 tiles, varying tile_k,
  sigma staging, and input buffer depth.  Measured TOPS and latency
  on Strix hardware confirm rank 1 is the empirical best.}
\begin{tabular}{@{}rrrrrr@{}}
\toprule
\textbf{Rank} & $\boldsymbol{\Tk}$ & $\boldsymbol{\sfac}$ & $\boldsymbol{\dA}$ & \textbf{Latency} & \textbf{TOPS} \\
\midrule
\textbf{1} & \textbf{96} & \textbf{2} & \textbf{1} & \textbf{6.30\,ms} & \textbf{25.46} \\
2          & 80          & 2          & 1          & 6.62\,ms          & 24.24 \\
3          & 72          & 2          & 1          & 6.85\,ms          & 23.42 \\
4          & 48          & 4          & 1          & 8.21\,ms          & 19.54 \\
5          & 48          & 4          & 2          & 7.63\,ms          & 21.05 \\
\bottomrule
\end{tabular}
\end{table}

\paragraph{Channel and core utilization.}
With two inputs (A, B) and one output (C), each MemTile uses
all 6~MM2S channels (4 for L2$\to$L1 split of A, 1 for L2$\to$L1
broadcast of B, 1 for L2$\to$L3 output of C) and all 6~S2MM
channels (1 each for L3$\to$L2 input of A and B, 4 for
L1$\to$L2 join of C).  GEMM saturates the channel budget, so
C5 and the 4-row physical limit both cap $r$ at four.  All 8
MemTiles, all 32~compute tiles, and 96 of 96 DMA channels are in
use.

%% ----------------------------------------------------------------
\subsection{Walkthrough: Softmax}
\label{sec:walkthrough-softmax}

For a 262{,}144-element bf16 softmax on XDNA\,2, the search
generates 168~candidates, all of which clear C1--C6 (small
per-tile L1, single input/output).  The cost model identifies DMA as
the bottleneck for every candidate: three vectorized passes
over a 512-element tile cost ${\sim}1.3\,\mu$s of compute,
while the L2$\to$L1 transfer takes ${\sim}4.2\,\mu$s.

Table~\ref{tab:softmax-candidates} shows the best candidate at
each core count.  Latency drops with every doubling of cores
because each added column brings its own MemTile and
DMA-channel budget; the gap from 16 to 32~cores narrows
because compute time per tile starts to bound latency.
An exhaustive sweep over
$\{$cores, tile$\} \in \{1,4,8,16,32\}{\times}\{512,1024,2048,4096\}$
finds 99\,$\mu$s as the empirical best (32 cores, tile~4096);
the autoscheduler picks 103\,$\mu$s (tile~512), a 4\% gap that
keeps the L1 footprint small.

\begin{table}[htb]
\centering\small
\caption{Softmax top candidate per core count
  ($N{=}262{,}144$ bf16, XDNA\,2; tile 512, double-buffered).}
\label{tab:softmax-candidates}
\Description{Table showing one row per core count from 1 to 32,
  with grid shape, columns used, and measured hardware latency.
  Measured latency decreases monotonically with cores.}
\begin{tabular}{@{}rrrr@{}}
\toprule
\textbf{Cores} & \textbf{Grid} & \textbf{Cols} & \textbf{Measured} \\
\midrule
1                & 1$\times$1            & 1 of 8         & 770\,$\mu$s \\
4                & 4$\times$1            & 1 of 8         & 249\,$\mu$s \\
8                & 4$\times$2            & 2 of 8         & 158\,$\mu$s \\
16               & 4$\times$4            & 4 of 8         & 120\,$\mu$s \\
\textbf{32}      & \textbf{4$\times$8}   & \textbf{8 of 8}& \textbf{103\,$\mu$s} \\
\bottomrule
\end{tabular}
\end{table}

\paragraph{Channel and core utilization.}
With one input and one output, each active MemTile uses 5 of
6~MM2S channels (4 for the L2$\to$L1 split across the 4~cores,
1 for the L2$\to$L3 output) and 5 of 6~S2MM channels (1 for the
L3$\to$L2 input, 4 for the L1$\to$L2 join).  The 4-row
physical limit binds before the channel limit, leaving one
channel of headroom in each direction.  The chosen schedule
activates all 8~MemTiles, all 32~compute tiles, and 80 of
96~DMA channels.

The same schedule maps onto XDNA as a $4{\times}4$ grid using
16~cores and 64 of 64~channels.  Measured latency is
338\,$\mu$s, consistent with the ${\sim}3.4{\times}$
DRAM-bandwidth gap between the two devices.  Both runs verify
against a float-32 reference (max relative error 3\%, within
bf16 three-pass precision).

\paragraph{Residual compile-time failures.}
If unmodeled NoC congestion or L1 fragmentation rejects a candidate,
the ranked list supplies the next --- a compile-time failure, never a
wrong output.  Backend feedback remains future work.

\section{Evaluation}
\label{sec:eval}

We evaluate \aiehalide{} along two axes:
(1)~operator-level throughput versus hand-tuned baselines, and
(2)~cross-generation portability between XDNA and XDNA\,2.

\subsection{Experimental Setup}
\label{sec:setup}

\paragraph{Hardware.}
(1)~\textbf{XDNA} (AIE2): a $4{\times}5$ array of 20 compute
tiles at 1.25\,GHz; the shim tile in one column is unavailable,
so we use a $4{\times}4$ subset (16 cores).  Peaks for this
mapping: 10.24/2.56/5.12\,TOPS (int8/int16/bf16).
(2)~\textbf{XDNA\,2} (AIE2P): a $4{\times}8$ array of 32 compute
tiles with 2048-bit accumulators; peaks 40.96/10.24/20.48\,TOPS.
Peaks computed as $\text{cores} \times \text{MACs/cyc} \times f \times 2$.
Reported throughputs are averages over 10 timed iterations after
5 warmups.

\paragraph{Host.}
The autoscheduler search runs sequentially on an AMD EPYC
9684X (Zen 4 + 3D V-Cache) host with 62\,GiB RAM, compiled
with g++ -O3.

\paragraph{Toolchain and methodology.}
mlir-aie~\cite{mlir-aie} for MLIR compilation; Peano~\cite{llvm-aie}
or xchesscc~\cite{amd-chess} for tile code; XRT~2.17 for host
runtime.  The compiler supports auto-generated and external
(\texttt{aie\_kernel}) compute paths (\S\ref{sec:kernels}).
Auto-generated GEMM kernels currently trail hand-tuned ones by
${\sim}$15--30\% (active work); GEMM headline numbers therefore
use AIE-API \texttt{aie::mmul} microkernels---the same library
used by IRON~\cite{iron} and StB~\cite{strikingbalance}---to
isolate the dataflow compiler's contribution.

\subsection{GEMM Performance}
\label{sec:gemm-results}

All results are verified correct; the same Halide source compiles
to both platforms by changing only the target string.

\begin{table}[htb]
\centering
\small
\caption{GEMM throughput on \textbf{XDNA} (16 AIE2 tiles).
  ``brow'' / ``bcol'' = B row-major / column-major.}
\label{tab:gemm-xdna}
\Description{GEMM performance table across data types, sizes, and
  configurations on XDNA with throughput and efficiency.}
\footnotesize
\begin{tabular}{@{}llllrr@{}}
\toprule
\textbf{Size} & \textbf{Type} & \textbf{Tile ($m{\times}k{\times}n$)} & \textbf{Flow} &
  \textbf{TOPS} & \textbf{\%Pk} \\
\midrule
\multicolumn{6}{@{}l}{\textit{Int8 (peak = 10.24\,TOPS)}} \\
4032 & i8$\to$i8   & $112{\times}112{\times}112$  & brow
  & 5.42 & 53\% \\
4096 & i8$\to$i16  & $64{\times}64{\times}64$   & brow
  & 2.64 & 26\% \\
4096 & i8$\to$i32  & $64{\times}128{\times}128^{\dagger}$   & brow
  & 3.07 & 30\% \\
\midrule
\multicolumn{6}{@{}l}{\textit{Int16 (peak = 2.56\,TOPS)}} \\
4096 & i16$\to$i16 & $64{\times}64{\times}32$ & bcol
  & 1.15 & 45\% \\
4096 & i16$\to$i32 & $64{\times}64{\times}64^{\dagger}$ & brow
  & 1.36 & 53\% \\
\midrule
\multicolumn{6}{@{}l}{\textit{Bf16 (peak = 5.12\,TOPS)}} \\
4096 & bf16$\to$bf16 & $64{\times}64{\times}64$ & brow
  & 1.98 & 39\% \\
4096 & bf16$\to$f32 & $64{\times}64{\times}64$ & brow
  & 1.95 & 38\% \\
\bottomrule
\end{tabular}

\vskip0.2em
\raggedright\footnotesize{Sizes are $M{=}K{=}N$ unless shown as $M{\times}K{\times}N$.
  All rows compiled with Peano~\cite{llvm-aie} (open-source).
  $^{\dagger}$Autoscheduler-selected tile.}
\end{table}

\begin{table}[htb]
\centering
\small
\caption{GEMM throughput on \textbf{XDNA\,2} (32 AIE2P tiles).
  Same Halide source as Table~\ref{tab:gemm-xdna}.}
\label{tab:gemm-xdna2}
\Description{GEMM performance table across data types and
  configurations on XDNA\,2 with throughput and efficiency.}
\footnotesize
\resizebox{\columnwidth}{!}{%
\begin{tabular}{@{}llllrr@{}}
\toprule
\textbf{Size} & \textbf{Type} & \textbf{Tile ($m{\times}k{\times}n$)} & \textbf{Flow} &
  \textbf{TOPS} & \textbf{\%Pk} \\
\midrule
\multicolumn{6}{@{}l}{\textit{Int8 (peak = 40.96\,TOPS)}} \\
$4032{\times}4320{\times}4608$ & i8$\to$i8
  & $144{\times}96{\times}192^{\dagger}$ & brow, $\sfac{=}2$
  & 25.46 & 62\% \\
4096 & i8$\to$i8   & $128{\times}128{\times}128^{\dagger}$ & brow
  & 22.13 & 54\% \\
3840 & i8$\to$i16  & $96{\times}64{\times}96$ & brow
  & 14.97 & 37\% \\
4096 & i8$\to$i32  & $128{\times}128{\times}64^{\dagger}$ & brow
  & 10.31 & 25\% \\
\midrule
\multicolumn{6}{@{}l}{\textit{Int16 (peak = 10.24\,TOPS)}} \\
4096 & i16$\to$i16 & $128{\times}32{\times}128^{\dagger}$ & brow
  & 6.18 & 60\% \\
2048 & i16$\to$i32 & $64{\times}64{\times}64^{\dagger}$ & brow
  & 5.41 & 53\% \\
\bottomrule
\end{tabular}}

\vskip0.2em
\raggedright\footnotesize{Sizes are $M{=}K{=}N$ unless shown as $M{\times}K{\times}N$.
  $^{\dagger}$Autoscheduler-selected tile.
  Brow preferred on XDNA\,2: 8-column DMA strides exceed bcol limits at large~$K$.}
\end{table}

Tables~\ref{tab:gemm-xdna} and~\ref{tab:gemm-xdna2} cover three
data types per generation, with autoscheduler-selected tiles
marked $^{\dagger}$.  On XDNA\,2, the headline result is
25.46\,TOPS (62\% of peak) for $4032{\times}4320{\times}4608$
i8 GEMM with asymmetric $144{\times}96{\times}192$ tiles and
$\sfac{=}2$; i16 reaches 60\% with $128{\times}32{\times}128$.
On XDNA, i8 reaches 53\% at $112^3$.

The autoscheduler discovers platform-dependent layouts: bcol
works on XDNA, but brow is required on XDNA\,2 because
8-column DMA strides exceed bcol limits at large~$K$.  It also
produces asymmetric tiles (e.g., $144{\times}96{\times}192$ on
XDNA\,2) that outperform square tiles by 19--68\% on
wider-accumulator types ($i8 \to i32$, $i16 \to i32$).  The
cost model attains $1.4{\times}$ geometric-mean prediction
error; the L2 staging factor $\sfac$ contributes most ---
omitting it raises error to $2.3{\times}$.

\subsection{Comparison with Prior Work}
\label{sec:comparison}

Table~\ref{tab:comparison} compares \aiehalide{} against
StB~\cite{strikingbalance} (hand-tuned IRON), framing the
trade-off explicitly: hand tuning achieves higher peak (66\%
on XDNA, 93\% on XDNA\,2 for i8) at the cost of expert effort
and per-generation rewrites, while \aiehalide{} reaches 53\%
/ 62\% automatically and ports across generations with zero
source changes.  The 53/62\% versus 66/93\% delta originates in
the microkernel path, not the autoscheduled dataflow
and tiling.
MLIR-AIR~\cite{mlir-air} reports up to 78.7\% (i16),
59.1\% (i8), and 48.6\% (bf16) on XDNA using auto-generated
dataflow with hand-optimized MLIR-AIE kernels; on the same
XDNA platform \aiehalide{} reaches 53\% / 53\% / 39\% across
these three dtypes, rising to 60\% (i16) and 62\% (i8) on
XDNA\,2.
ARIES~\cite{aries} reports 0.078\,TOPS/core on Versal\texttrademark{}
(i16, 20~cores; different SoC).

\begin{table}[htb]
\centering
\small
\caption{GEMM comparison with StB~\cite{strikingbalance}
  (hand-tuned IRON, $k_{\text{mt}}$ staging, B~col-major).}
\label{tab:comparison}
\Description{Table comparing GEMM throughput between \aiehalide{}
  and StB across NPU generations.}
\scriptsize
\setlength{\tabcolsep}{2pt}
\begin{tabular}{@{}lllrrl@{}}
\toprule
\textbf{Work} & \textbf{Type} & \textbf{Size} &
  \textbf{TOPS} & \textbf{\%Pk} & \textbf{Notes} \\
\midrule
\multicolumn{6}{@{}l}{\textit{XDNA (AIE2, 16 tiles, peak 10.24\,TOPS int8)}} \\
\textbf{Ours}& i8  & 4032 & 5.42 & 53 & $112{\times}112{\times}112$, brow \\
StB          & i8  & best & 6.76 & 66 & --- \\
\midrule
\multicolumn{6}{@{}l}{\textit{XDNA\,2 (AIE2P, 32 tiles, peak 40.96\,TOPS int8)}} \\
\textbf{Ours}& i8& $4032{\times}4320{\times}4608^{\dagger}$
  & 25.46 & 62 & brow, $\sfac{=}2$ \\
StB          & i8  & best & 38.05 & 93 & --- \\
\cmidrule{1-6}
\textbf{Ours}& i16& 4096 & 6.18 & 60 & $128{\times}32{\times}128^{\dagger}$, brow \\
\bottomrule
\end{tabular}

\vskip0.2em
\raggedright\footnotesize{Sizes are $M{=}K{=}N$ unless shown as $M{\times}K{\times}N$.
  $^{\dagger}$Autoscheduler-selected tile.}
\end{table}

\subsection{Beyond GEMM: Vision, ML, and Productivity}
\label{sec:beyond-gemm}

\begin{figure}[t]
\centering
\tikzfig[\columnwidth]{\begin{tikzpicture}
\begin{axis}[
    ybar,
    bar width=6pt,
    width=\columnwidth,
    height=2.6cm,
    ylabel={SLOC},
    ylabel style={font=\small},
    symbolic x coords={EltMul, Blur, MatMul, Unsharp, ColorDet,
                       EdgeDet, Sobel},
    xtick=data,
    x tick label style={rotate=40, anchor=east, font=\scriptsize},
    ymin=0, ymax=380,
    enlarge x limits=0.06,
    grid=major,
    grid style={dashed, gray!15},
    every axis plot/.append style={fill opacity=0.9},
    tick label style={font=\scriptsize},
]

% Hand-written IRON
\addplot[fill=red!65, draw=red!80!black] coordinates {
    (EltMul, 150) (Blur, 180) (MatMul, 250)
    (Unsharp, 220) (ColorDet, 234) (EdgeDet, 290) (Sobel, 260)
};

% Ours
\addplot[fill=blue!55, draw=blue!80!black] coordinates {
    (EltMul, 52) (Blur, 58) (MatMul, 85)
    (Unsharp, 78) (ColorDet, 95) (EdgeDet, 105) (Sobel, 92)
};

% Reduction annotations
\node[font=\scriptsize\bfseries, color=green!50!black]
  at (axis cs:EltMul,185) {2.9$\times$};
\node[font=\scriptsize\bfseries, color=green!50!black]
  at (axis cs:Blur,215) {3.1$\times$};
\node[font=\scriptsize\bfseries, color=green!50!black]
  at (axis cs:MatMul,285) {2.9$\times$};
\node[font=\scriptsize\bfseries, color=green!50!black]
  at (axis cs:Unsharp,255) {2.8$\times$};
\node[font=\scriptsize\bfseries, color=green!50!black]
  at (axis cs:ColorDet,269) {2.5$\times$};
\node[font=\scriptsize\bfseries, color=green!50!black]
  at (axis cs:EdgeDet,325) {2.8$\times$};
\node[font=\scriptsize\bfseries, color=green!50!black]
  at (axis cs:Sobel,295) {2.8$\times$};

\end{axis}
\end{tikzpicture}}
\caption{Source lines of code, hand-written IRON (red) vs.\
  \aiehalide{} (blue), across seven representative benchmarks
  (shared infrastructure excluded).  Green annotations show
  per-benchmark reduction; average 2.8$\times$ across the suite.}
\label{fig:sloc}
\Description{Bar chart comparing SLOC between hand-written IRON (red)
  and AIEHalide (blue) across seven benchmarks, showing 2.5--3.1x
  reduction.}
\end{figure}
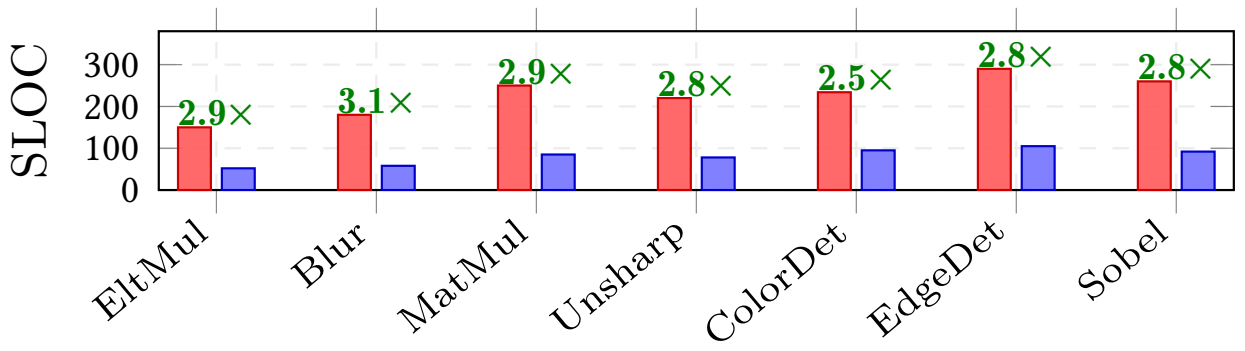

Table~\ref{tab:hw-port} validates cross-generation portability on
a subset of our 43-design suite (19~vision, 24~ML); all listed
designs compile and pass functional verification on both platforms
with \textbf{zero source changes}.  Profiled XDNA\,2 activations
and elementwise kernels are sub-millisecond; convolutions span
217\,$\mu$s--1.5\,ms.  Three-pass bf16 softmax uses all 16/32
cores on XDNA/XDNA\,2 by replicating a
shim$\to$MemTile$\to$\,4-core split per column, enforcing C5's
six-channel limit per column instead of globally.

\begin{table}[htb]
\centering
\small
\caption{Cross-platform coverage: one Halide source on XDNA
  ($4{\times}4$) and XDNA\,2 ($4{\times}8$).}
\label{tab:hw-port}
\Description{Table showing designs compiling and passing verification
  on both XDNA and XDNA\,2 from a single source, with workload size
  and end-to-end latency where profiled.}
\scriptsize
\setlength{\tabcolsep}{4pt}
\renewcommand{\arraystretch}{0.82}
\begin{tabular}{@{}llcc@{}}
\toprule
\textbf{Design} & \textbf{Workload} & \textbf{XDNA} & \textbf{XDNA\,2} \\
\midrule
blur two-stage              & 4096 elem u8                 & \checkmark (731\,$\mu$s)                  & \checkmark (497\,$\mu$s)                  \\
sobel                       & 1920$\times$1080 RGBA        & \checkmark (9{,}669\,$\mu$s)              & \checkmark (5{,}286\,$\mu$s)              \\
edge detect                 & 1920$\times$1080 RGBA        & \checkmark (6{,}497\,$\mu$s)              & \checkmark (4{,}785\,$\mu$s)              \\
color detect                & 1920$\times$1080 RGBA        & \checkmark (3{,}005\,$\mu$s)              & \checkmark (2{,}946\,$\mu$s)              \\
color six-stage             & 1920$\times$1080 RGBA        & \checkmark (3{,}103\,$\mu$s)              & \checkmark (3{,}075\,$\mu$s)              \\
threshold                   & 1920$\times$1080 RGBA        & \checkmark (2{,}558\,$\mu$s)              & \checkmark (697\,$\mu$s)                  \\
unsharp mask                & 1920$\times$1080 RGBA        & \checkmark (2{,}928\,$\mu$s)              & \checkmark (713\,$\mu$s)                  \\
\midrule
sigmoid bf16                & 65{,}536 elem                & \checkmark (710\,$\mu$s)                  & \checkmark (104\,$\mu$s)                  \\
silu bf16                   & 65{,}536 elem                & \checkmark (1{,}185\,$\mu$s)              & \checkmark (103\,$\mu$s)                  \\
gelu bf16$^{b}$             & 65{,}536 elem                & \checkmark (1{,}181\,$\mu$s)              & \checkmark (116\,$\mu$s)                  \\
softmax bf16$^{a}$          & 262{,}144 elem               & \checkmark (338\,$\mu$s)                  & \checkmark (103\,$\mu$s)                  \\
relu bf16                   & 65{,}536 elem                & \checkmark (417\,$\mu$s)                  & \checkmark (81\,$\mu$s)                   \\
eltwise add bf16            & 65{,}536 elem                & \checkmark (515\,$\mu$s)                  & \checkmark (83\,$\mu$s)                   \\
conv2d $1{\times}1$ i8      & $1024{\times}64{\times}64$   & \checkmark (244\,$\mu$s)                  & \checkmark (217\,$\mu$s)                  \\
conv3d $3{\times}3{\times}3$ i8 & $216{\times}1728{\times}64$ & \checkmark (3{,}919\,$\mu$s)              & \checkmark (1{,}451\,$\mu$s)              \\
\bottomrule
\end{tabular}

\vskip0.2em
\raggedright\scriptsize{
  \checkmark{} = compiled and hardware-verified; parentheses give
  end-to-end latency (5 runs after 2 warmups).  Conv shapes are
  $N_{\text{spatial}}{\times}C_{\text{in}}{\times}C_{\text{out}}$.
  $^{a}$Three-pass bf16 softmax at maximal utilization: full
  $4{\times}4$ / $4{\times}8$ compute grid (16 cores XDNA, 32 cores
  XDNA\,2), per-column split DMA, device-derived L1 tile (1024 XDNA,
  512 XDNA\,2).
  $^{b}$GELU: Pad\'e tanh approximation.}
\end{table}

Compared to hand-written IRON, \aiehalide{} reduces source code
by $2.8\times$ on average across seven benchmarks
(Figure~\ref{fig:sloc}; both counts exclude shared
infrastructure).  The same Halide source compiles to both XDNA
and XDNA\,2 with zero source changes.

\section{Related Work}
\label{sec:related}

\paragraph{Hand-tuned GEMM and dataflow on AMD NPUs.}
IRON~\cite{iron} is the closest point of comparison: it exposes
dataflow topology, ObjectFifo channels, and DMA descriptors as an
explicit Python API, giving the programmer full control over the
hardware's resources.  Turning that control into full compute
utilization, however, takes an expert who can orchestrate the
dataflow by hand to keep the tiles fed and minimize communication
overhead.  Taka
et~al.~\cite{strikingbalance} drive a single GEMM to near-peak
throughput across NPU generations by hand, combining multi-level
tiling, $k_{\text{mt}}$ staging, and a column-major $B$ layout, and
show how the best configuration shifts between XDNA and XDNA2;
Wang et~al.~\cite{asymmetricbuffering} add asymmetric ping-pong buffer
depths to raise utilization further.  These efforts define the
performance ceiling we target, but each schedule is written and tuned
by hand for one operator and one device.  \aiehalide{} derives this
tiling, staging, layout, and buffering automatically from Halide IR,
and re-derives it per device from a single source.

\paragraph{DSLs and compilers for spatial NPU dataflow.}
MLIR-AIR~\cite{mlir-air} compiles affine loop nests into AIE
dataflow.  Its programming model is a spatial compute
hierarchy---\texttt{air.launch}, \texttt{air.segment}, and
\texttt{air.herd}, mirroring the DDR, L2, and L1 memory levels---with
an asynchronous, token-based execution model.  Starting from loop
nests, the compiler decides tiling and placement during lowering.
ARIES~\cite{aries} offers a tile-based programming model for AIE and
targets Versal\texttrademark{}, and CHARM~\cite{charm} composes
multiple accelerator kernels on the same device.
Triton-AIR~\cite{triton-air} compiles Triton end-to-end to the NPU
without a kernel library: \texttt{triton-shared} lowers the kernel to
a compact linalg graph, and an MLIR-AIR backend materializes tiling,
DMA movement, and tile execution, emitting vectorized micro-kernels
directly.  The tiling, bufferization, and vectorization are driven by
hand-written MLIR Transform-dialect scripts, and, following Triton's
programming model, algorithm and schedule stay fused in one
tile-level program.  There is thus no cost-model autoscheduler and no
Halide-style scheduling control, so retargeting a kernel to a new
shape or device means rewriting the Transform script by hand.
\aiehalide{} instead derives this lowering from Halide IR and the
schedule, and falls back to a hand-tuned kernel where it wins.
TileLoom~\cite{tileloom} automatically plans dataflow for tile-based
languages on spatial dataflow accelerators, placing and routing tiles
under resource limits---a concern \aiehalide{} shares, but which we
approach through Halide's algorithm--schedule split and a
feasibility-first autoscheduler.
Interstellar~\cite{interstellar} reuses Halide's scheduling language to
\emph{explore} DNN accelerator designs under an energy model, whereas
\aiehalide{} compiles onto fixed, compile-or-fail silicon.
On cache-managed targets, TVM/Ansor~\cite{ansor} and the Halide
autoschedulers~\cite{mullapudi2016,adams2019} search a space in which
overflowing on-chip capacity only degrades performance; \aiehalide{}
must instead satisfy hard L1, alignment, and DMA-channel budgets or
fail to compile, which reshapes both the search space and the cost
model.

\paragraph{Halide beyond CPUs.}
Halide's~\cite{halide} separation of algorithm from schedule has been
retargeted well beyond its original CPU/GPU setting.
Hetero-Halide~\cite{hetero-halide} and Spatial~\cite{spatial} generate
FPGA accelerators, Distributed Halide~\cite{dist-halide} targets MPI
clusters, and Anderson et~al.~\cite{anderson2021} automatically
schedule imaging and vision pipelines for GPUs.  Closer to the AIE,
Vyasa~\cite{vyasa} vectorizes tensor convolutions for a single AI
Engine tile and SPARTA~\cite{sparta} accelerates stencil computation on
Versal, but neither addresses the multi-tile dataflow, channel
allocation, and memory-hierarchy staging that a full NPU array
requires.  \aiehalide{}, by contrast, targets the full array: from a
single algorithm--schedule description it allocates the tiles,
communication channels, and multi-level buffers of the whole NPU
under its hard capacity and channel budgets.

\section{Conclusion}
\label{sec:conclusion}

Halide's algorithm--schedule separation maps naturally to spatial
NPU dataflow.  \aiehalide{} adds constrained autoscheduling over
tiles, cores, buffers, layouts, staging, and microkernels under hard
L1/alignment/channel limits.  Across 43~designs on both XDNA
generations, XDNA\,2 GEMM reaches 25.46\,TOPS i8 (62\% of peak) and
6.18\,TOPS i16 (60\%); auto-generated GEMM kernels trail hand-tuned
C++ by ${\sim}$15--30\%.  Future work spans closing this microkernel
gap, a hybrid cost model that profiles top-ranked feasible
candidates, backend feedback for schedules that fail downstream,
deeply fused attention and FFN pipelines, and retargeting the device
model to other dataflow arrays.

\bibliographystyle{ACM-Reference-Format}
\bibliography{references}

\end{document}